\documentclass[preprint,12pt]{elsarticle}
\usepackage{lmodern}
\usepackage{amsmath,amssymb,amsthm}
\usepackage{graphicx,pgf,tikz,xcolor,booktabs,array}
\usepackage[colorlinks=true,linkcolor=blue,citecolor=blue]{hyperref}
\graphicspath{{figures/}}
\journal{Journal of Computational Physics}

\newtheorem{theorem}{Theorem}
\newtheorem{lemma}{Lemma}

\newcommand{\D}{\Delta}

\newcommand{\bEx}{\bar E_x}
\newcommand{\bBx}{\bar B_x}

\begin{document}
\begin{frontmatter}
\title{Charge-conserving and implicit \\ X-dispersionless Maxwell solvers \\ for particle-in-cell simulations \\ of laser--plasma interaction}
\author{Alexander Pukhov}
\ead{pukhov@tp1.uni-duesseldorf.de}
\author{Thomas C. Wilson}
\address{Institut f\"ur Theoretische Physik I, Heinrich-Heine-Universit\"at D\"usseldorf, 40225 D\"usseldorf, Germany}

\begin{abstract}
The rhombi-in-plane (RIP) Maxwell solver for particle-in-cell simulations propagates electromagnetic waves along one
selected axis without numerical dispersion. We show that the RIP step can be written as a set of discrete Maxwell
equations in which only the longitudinal fields that couple the transverse field components remain to be chosen,
and that every such choice, used consistently by both propagation directions, conserves the discrete Gauss law
exactly. This yields two new variants of the solver. An explicit variant makes the original solver
charge-conserving with standard charge-conserving current deposition. An implicit variant conserves a discrete
field energy exactly, is unconditionally stable and keeps the dispersion-free axis; it removes the time-step
restriction of the explicit solver on fine transverse grids at the cost of one linear solve per step, which reduces
to tridiagonal systems. Both variants extend to quasi-cylindrical geometry with any number of azimuthal modes and a
charge-conserving deposition per mode. We further show that a charge-conserving current filter must smooth all
current components in the same way as the charge density to keep relativistically drifting plasmas stable. With
this filter, the implicit variant shows no numerical Cherenkov growth in streaming-plasma tests on fine transverse
grids. In laser-wakefield benchmarks the solvers agree with the quasi-cylindrical pseudo-spectral code FBPIC, and
the implicit variant remains stable with up to 16 azimuthal modes. The dispersion-free axis also makes the method
attractive for high-harmonic generation at overdense targets.
\end{abstract}

\end{frontmatter}

\section{Introduction}
\label{sec:intro}

Particle-in-cell (PIC) codes advance the electromagnetic fields on a grid and the plasma as macro-particles. The
standard field solver is the finite-difference time-domain scheme of Yee \cite{Yee1966}. It is local, cheap and
charge-conserving when combined with a charge-conserving current deposition \cite{Villasenor1992,Esirkepov2001}, but
its numerical dispersion makes light propagate slower than $c$. Many problems of relativistic laser--plasma
interaction have a distinguished axis along which this error matters most. In laser- and beam-driven plasma
accelerators the driver is followed over millimetres to metres, and the dispersion along the propagation axis
accumulates into phase errors, wrong dephasing, and the numerical Cherenkov instability (NCI) of relativistic particles
\cite{Godfrey1974,Lehe2013,Vay2011}. At overdense targets, high-order harmonics and attosecond pulses are generated at
the relativistically oscillating surface \cite{Baeva2006,Teubner2009} and can be focused coherently to intensities far
above that of the driver \cite{Gordienko2005}; the phase error of the solver grows with the harmonic order. Ion
acceleration from thin foils \cite{Wilks2001,Macchi2013} adds solid densities and the need to resolve the skin layer.

Several approaches reduce the dispersion error. Explicit solvers with extended stencils reduce it, but do not remove
it, along the propagation axis \cite{Cole1997,Karkkainen2006,Cowan2013,Blinne2018}. Pseudo-spectral solvers (PSATD)
\cite{Haber1973,Vay2013} are free of vacuum dispersion; their quasi-cylindrical version, implemented in the widely used
code FBPIC \cite{Lehe2016}, is a standard tool for laser wakefield acceleration. These solvers are global in space,
conserve charge through a current correction in Fourier space, and use filters or Galilean coordinates
\cite{GodfreyVay2015,Lehe2016b,Kirchen2016} to control the NCI. Implicit and energy-conserving PIC methods
\cite{Chen2011,Markidis2011,Lapenta2017} and unconditionally stable finite-difference schemes, such as
alternating-direction implicit \cite{Namiki1999,Zheng2000}, Crank--Nicolson \cite{Sun2003} and hybrid
implicit-explicit schemes that are implicit along one direction only \cite{Chen2006}, remove the time-step limit of
explicit schemes.

The rhombi-in-plane (RIP) solver \cite{Pukhov2020} is the starting point of this paper. It chooses the time step
$\tau$ equal to the cell size $h_x$ along the selected axis $x$ (in units with $c = 1$) and transports the transverse
field components exactly one cell per step along $x$, as in the one-dimensional advective scheme
\cite{BirdsallLangdon}, while the transverse plane is discretised as in the Yee scheme. Plane waves along $x$
therefore have no numerical dispersion. The stencil is compact, and the transverse electric and magnetic fields are
co-located, so that the force on a relativistic beam is computed without interpolation error. The original scheme has
two limitations. First, it advances a second, half-step set of fields to evaluate the transverse coupling, and as a
result the discrete Gauss law is not conserved. Second, it is explicit and stable only if the transverse cells are
larger than the time step, by a factor $\sqrt2$ in 3D. This excludes fine transverse grids, which are needed for
narrow beams, near the axis of quasi-cylindrical (RZ) simulations and for many azimuthal modes.

We address both limitations by rewriting the RIP step as a set of discrete Maxwell equations. In this form the only
free element is the pair of longitudinal fields that enter the transverse coupling; we call their choice the
\emph{closure}. We show that every closure shared by the two transport directions conserves the discrete Gauss law
and $\nabla\cdot\mathbf B$ exactly. An explicit closure, which we call RIP-CC, then makes the scheme
charge-conserving with a single set of fields. A space-time centred closure, which we call the box iRIP, turns the
scheme into a box scheme \cite{Wendroff1960,Preissmann1961,Keller1971} along $x$: it conserves a discrete field
energy exactly, has no stability limit, keeps the exact transport along $x$, and requires one linear solve per step
that reduces to tridiagonal systems. Unlike the implicit schemes cited above, it is implicit only in the transverse
coupling of the two longitudinal field components, and its particle coupling is that of the explicit scheme.

Section~\ref{sec:structure} recalls the RIP step and derives its averaged form and the conservation of the Gauss
law. Section~\ref{sec:closures} introduces the closures and their properties, Sec.~\ref{sec:filter} a current
filter that keeps the Gauss law exact, and Sec.~\ref{sec:solve} the solution of the implicit system.
Section~\ref{sec:rz} extends the method to azimuthal modes. Section~\ref{sec:results} presents tests with the code
VLPL, including comparisons with FBPIC, and Sec.~\ref{sec:concl} discusses applications and open questions. Proofs and
implementation details are given in the appendices.

\section{The RIP step and its averaged form}
\label{sec:structure}

\subsection{Grid and transport}
We use units with $c=1$ and $\D \equiv \tau = h_x$. Fields live at integer times $t^n = n\tau$, currents at
$t^{n+1/2}$. Table~\ref{tab:grid} gives the positions of all components: the transverse pairs are co-located, the
longitudinal components sit at the centres of the integer and half-integer transverse cells, and the charge
density lives at $(i+\frac12,j,k)$, half a cell along $x$ from $E_x$ \cite{Pukhov2020}. We write
$\mu_x f_{i+1/2} = (f_i+f_{i+1})/2$ for the average and $\delta_x f_{i+1/2} = (f_{i+1}-f_i)/\D$ for the difference
along $x$, $\mu_t$ and $\delta_t$ for the same operations in time, and $\delta_y,\delta_z$ for the centred transverse
differences of the Yee scheme. The transverse cell sizes are $h_y$, $h_z$; we write $h_\perp$ when they are equal.

\begin{table}[t]
\centering
\caption{Positions of the field, current and charge components on the RIP grid (cell indices; time level).}
\label{tab:grid}
\begin{tabular}{lll}
\toprule
quantity & position & time\\
\midrule
$E_x$ & $(i,j,k)$ & $n$\\
$E_y,\ B_z$ & $(i,j+\frac12,k)$ & $n$\\
$E_z,\ B_y$ & $(i,j,k+\frac12)$ & $n$\\
$B_x$ & $(i,j+\frac12,k+\frac12)$ & $n$\\
$\rho$ & $(i+\frac12,j,k)$ & $n$\\
$j_x$ & $(i,j,k)$ & $n+\frac12$\\
$j_y$ & $(i+\frac12,j+\frac12,k)$ & $n+\frac12$\\
$j_z$ & $(i+\frac12,j,k+\frac12)$ & $n+\frac12$\\
\bottomrule
\end{tabular}
\end{table}

The transport components
\begin{equation}
T^\pm_y = E_y \pm B_z,\qquad T^\pm_z = E_z \pm B_y
\end{equation}
move along the characteristics $x=\pm t$: $T^+_y$ and $T^-_z$ to $+x$, $T^-_y$ and $T^+_z$ to $-x$,
\begin{align}
T^+_y(i{+}1,n{+}1) &= T^+_y(i,n) + \D S^+_y, & T^-_y(i,n{+}1) &= T^-_y(i{+}1,n) + \D S^-_y,\label{eq:transy}\\
T^+_z(i,n{+}1) &= T^+_z(i{+}1,n) + \D S^+_z, & T^-_z(i{+}1,n{+}1) &= T^-_z(i,n) + \D S^-_z,\label{eq:transz}
\end{align}
with the sources at the cell centre $(i+\frac12,n+\frac12)$,
\begin{equation}
S^\pm_y = \Pi_y \pm \Omega_z,\quad S^\pm_z = \Pi_z \pm \Omega_y,\qquad
\begin{aligned}
\Pi_y &= \delta_z\bBx - j_y, & \Pi_z &= -\delta_y\bBx - j_z,\\
\Omega_y &= -\delta_z\bEx, & \Omega_z &= \delta_y\bEx .
\end{aligned}
\label{eq:sources}
\end{equation}
The longitudinal fields are advanced by the corrector
\begin{align}
E_x^{n+1} &= E_x^n + \D\left(\delta_y\mu_tB_z - \delta_z\mu_tB_y - j_x\right),\label{eq:corrE}\\
B_x^{n+1} &= B_x^n - \D\left(\delta_y\mu_tE_z - \delta_z\mu_tE_y\right),\label{eq:corrB}
\end{align}
with the transverse fields averaged over the step, $\mu_tF = (F^n+F^{n+1})/2$. The fields $\bEx$, $\bBx$ in the
sources are located at $(i+\frac12,n+\frac12)$ and are not yet specified; their choice is the closure
(Sec.~\ref{sec:closures}).

\subsection{Averaged form}
If both members of each transport pair use the same $\bEx,\bBx$, adding and subtracting the two transport
equations of a pair turns (\ref{eq:transy})--(\ref{eq:corrB}) into the equivalent system
\begin{align}
\delta_tE_x &= \delta_y\mu_tB_z - \delta_z\mu_tB_y - j_x, & \delta_tB_x &= -\delta_y\mu_tE_z + \delta_z\mu_tE_y,\label{eq:avgx}\\
\mu_x\delta_tE_y &= \delta_z\bBx - \delta_x\mu_tB_z - j_y, & \mu_x\delta_tB_y &= \delta_x\mu_tE_z - \delta_z\bEx,\label{eq:avgy}\\
\mu_x\delta_tE_z &= \delta_x\mu_tB_y - \delta_y\bBx - j_z, & \mu_x\delta_tB_z &= \delta_y\bEx - \delta_x\mu_tE_y,\label{eq:avgz}
\end{align}
where (\ref{eq:avgy}) and (\ref{eq:avgz}) hold at $(i+\frac12,n+\frac12)$ (Lemma~\ref{lem:avg} in
\ref{app:gauss}). These are Maxwell's equations centred like a box scheme in the $(x,t)$ plane and like the Yee
scheme in the transverse plane. Because $\tau = h_x$, they are exact along the characteristics: without transverse
coupling the box scheme reduces to the exact shift. If the two transport directions used different longitudinal
fields, the sum equations would contain their difference as an extra source; this is why the characteristic closure
of Sec.~\ref{sec:box} conserves only a modified Gauss law.

\subsection{Charge and divergence conservation}
\label{sec:gauss}
We define the discrete Gauss law at the charge points $(i+\frac12,j,k)$ and the divergence of $\mathbf B$ at
$(i+\frac12,j+\frac12,k+\frac12)$,
\begin{equation}
G \equiv \delta_xE_x + \mu_x\left(\delta_yE_y + \delta_zE_z\right) = \rho,\qquad
\delta_xB_x + \mu_x\left(\delta_yB_y + \delta_zB_z\right) = 0,
\label{eq:gauss}
\end{equation}
which are the stencils of Eqs.~(47) and (50) of Ref.~\cite{Pukhov2020}. Applying the difference operators to the
averaged form shows that, for \emph{any} longitudinal fields $\bEx,\bBx$ shared by both transport directions,
\begin{equation}
G^{n+1} - G^n = -\D\left(\delta_xj_x + \delta_yj_y + \delta_zj_z\right),\qquad
(\nabla\cdot\mathbf B)^{n+1} = (\nabla\cdot\mathbf B)^n ,
\label{eq:gausscons}
\end{equation}
because the difference operators commute: $\bEx$ does not appear and $\bBx$ cancels (Theorem~\ref{thm:gauss} in
\ref{app:gauss}). If the current satisfies the discrete continuity equation
$\delta_t\rho + \delta_xj_x+\delta_yj_y+\delta_zj_z = 0$, the Gauss law is therefore conserved exactly.

This continuity equation is satisfied by the charge-conserving depositions of Villasenor and Buneman
\cite{Villasenor1992,Umeda2003} and of Esirkepov \cite{Esirkepov2001} on the charge grid of Table~\ref{tab:grid}.
Their current components are located at $\rho + \mathbf e_a/2$, so that $j_y,j_z$ are stored at $i+\frac12$, where
the transport sources need them; the original scheme averaged them \cite{Pukhov2020}. The two depositions differ only
in the divergence-free part of the current (\ref{app:deposit}); VLPL uses the Esirkepov scheme because it extends to
any shape order. A numerical check with random fields, currents and closures in a periodic 3D box confirms
(\ref{eq:gausscons}) to round-off (script \texttt{checks/gauss3d.py}). The shared source is also necessary: giving
each transport direction the current integrated along its own characteristic would break the conservation of
$\nabla\cdot\mathbf B$ (\ref{app:deposit}).

\section{Closures}
\label{sec:closures}

\subsection{The original two-chain closure}
In Ref.~\cite{Pukhov2020} the transverse sources use half-step fields advanced by a separate chain, and the corrector
uses the half-step transverse fields as well. Conservation of the Gauss law then requires the half-step fields to
equal the time average of the integer-step fields. An independently advanced chain does not satisfy this, and the
Gauss residual drifts.

\subsection{Explicit closure: RIP-CC}
\label{sec:ripcc}
The simplest closure that conserves the Gauss law is a half-step predictor of the longitudinal fields at integer
$i$, averaged to $i+\frac12$:
\begin{equation}
\begin{gathered}
E_x^* = E_x^n + \frac{\D}{2}\left(\delta_yB^n_z - \delta_zB^n_y - j_x\right),\qquad
B_x^* = B_x^n - \frac{\D}{2}\left(\delta_yE^n_z - \delta_zE^n_y\right),\\
\bEx = \mu_xE_x^*,\qquad \bBx = \mu_xB_x^*.
\end{gathered}
\label{eq:pred}
\end{equation}
One step of RIP-CC consists of the particle push with $\mathbf E^n,\mathbf B^n$ and the deposition of
$\mathbf j^{n+1/2}$, the predictor (\ref{eq:pred}), the transport (\ref{eq:transy}), (\ref{eq:transz}), and the
corrector (\ref{eq:corrE}), (\ref{eq:corrB}). Only one set of fields is stored. The vacuum dispersion relation is that
of the original scheme, exact along $x$ \cite{Pukhov2020}, and a von Neumann analysis with a cold plasma of plasma
frequency $\omega_p$ gives the stability condition
\begin{equation}
\frac{1}{\D^2} > \frac{1}{h_y^2} + \frac{1}{h_z^2} + \frac{\omega_p^2}{4}.
\label{eq:cfl}
\end{equation}
For $h_y = h_z = h_\perp$ and $\omega_p\tau\ll1$ this is $h_\perp > \sqrt2\,c\tau$.

\subsection{Implicit closures}
\label{sec:box}
\begin{figure}[t]
\centering
\resizebox{0.55\textwidth}{!}{\input{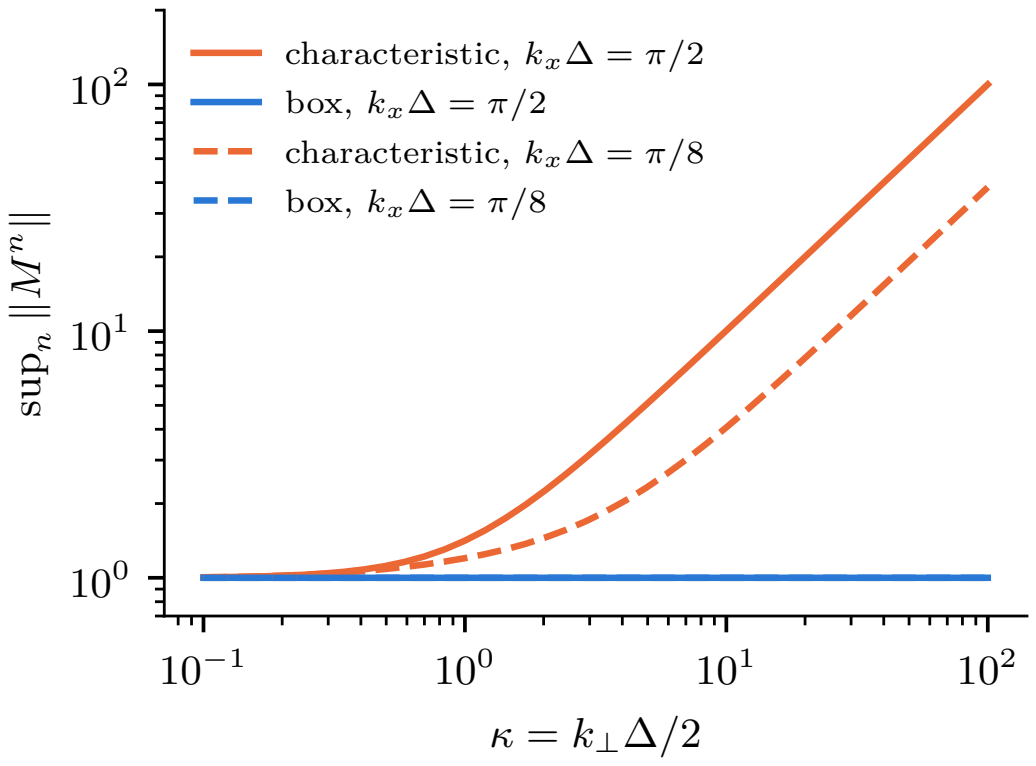}}
\caption{Maximum transient amplification $\sup_n\|M^n\|$ in the energy norm of the one-step matrix of a
Fourier mode $(k_x,k_\perp)$ (TE polarisation), against $\kappa = k_\perp\D/2$: characteristic closure and
box closure. The box closure is exactly unitary.}
\label{fig:gain}
\end{figure}

Condition (\ref{eq:cfl}) forbids transverse cells smaller than about $c\tau$. To remove it, the closure must be
implicit. A natural candidate averages $E_x$ along each characteristic separately (the characteristic closure,
Table~\ref{tab:closures}). It is neutrally stable mode by mode but does not conserve energy: the two transport
directions see different $\bEx$, so the scheme has no quadratic invariant equivalent to the field energy.
Figure~\ref{fig:gain} shows the maximum transient amplification $\sup_n\|M^n\|$ of the one-step matrix $M$ of a
Fourier mode in the energy norm. It grows as $\min(\kappa,\,2\kappa\sin(k_x\D/2))$ with $\kappa = k_\perp\D/2$, i.e.\ by
up to a factor of order $k_\perp\D/2$ for grid-scale transverse structure. In quasi-cylindrical geometry this
produces transient amplification by factors from about 10 ($m=0$) to several hundred ($m=50$) at $\D/h_r=10$.

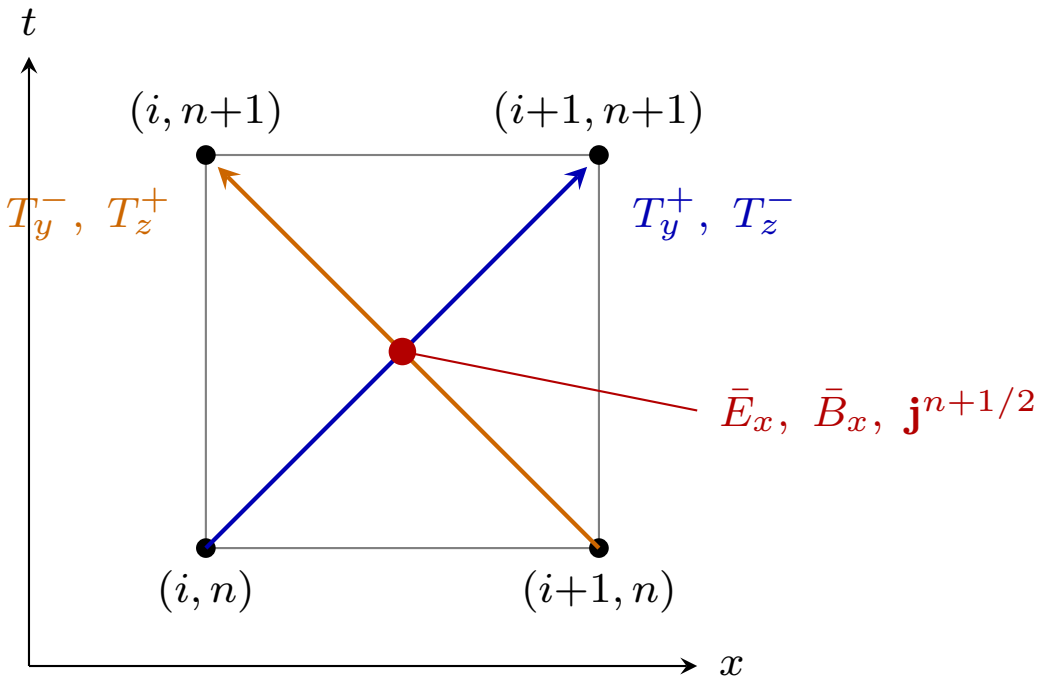
\begin{figure}[t]
\centering
\begin{tikzpicture}[scale=2.6,>=stealth]
  \draw[thin,gray] (0,0) rectangle (1,1);
  \foreach \x/\y/\l/\a in {0/0/{(i,n)}/below,1/0/{(i{+}1,n)}/below,0/1/{(i,n{+}1)}/above,1/1/{(i{+}1,n{+}1)}/above}
     {\fill (\x,\y) circle (0.025); \node[font=\scriptsize,\a] at (\x,\y) {$\l$};}
  \draw[->,thick,blue!70!black] (0,0) -- (0.97,0.97);
  \draw[->,thick,orange!80!black] (1,0) -- (0.03,0.97);
  \node[font=\scriptsize,blue!70!black,right] at (1.03,0.85) {$T^+_y,\ T^-_z$};
  \node[font=\scriptsize,orange!80!black,left] at (-0.03,0.85) {$T^-_y,\ T^+_z$};
  \fill[red!70!black] (0.5,0.5) circle (0.035);
  \draw[red!70!black,thin] (0.5,0.5) -- (1.25,0.35) node[right,font=\scriptsize] {$\bEx,\ \bBx,\ \mathbf j^{n+1/2}$};
  \draw[->] (-0.45,-0.3) -- (1.25,-0.3) node[right,font=\scriptsize] {$x$};
  \draw[->] (-0.45,-0.3) -- (-0.45,1.25) node[above,font=\scriptsize] {$t$};
\end{tikzpicture}
\caption{The $(x,t)$ cell of the RIP step with $c\tau = h_x$. The transverse transport components move along
the diagonals; their sources, the currents and, for the box closure, the averages $\bEx,\bBx$ of the four
corner values are located at the cell centre.}
\label{fig:cell}
\end{figure}

The \emph{box closure} instead uses the space-time average of the longitudinal fields over the $(x,t)$ cell,
\begin{equation}
\begin{gathered}
\bEx = \mu_x\mu_tE_x = \tfrac14\left[E_x(i,n)+E_x(i{+}1,n)+E_x(i,n{+}1)+E_x(i{+}1,n{+}1)\right],\\
\bBx = \mu_x\mu_tB_x,
\end{gathered}
\label{eq:box}
\end{equation}
for both transport directions (Fig.~\ref{fig:cell}). Every term of (\ref{eq:avgx})--(\ref{eq:avgz}) is then centred
at the cell centre of the $(x,t)$ plane, and the scheme is a box scheme \cite{Wendroff1960,Preissmann1961,Keller1971}
in $(x,t)$ combined with the Yee scheme in $(y,z)$. We call it the box iRIP. Since the closure is shared, the box
iRIP conserves the same Gauss law as RIP-CC, and the particle coupling is unchanged.

\subsection{Energy conservation of the box closure}
Let $W^n = \frac12\sum\left(|\mathbf E^n|^2 + |\mathbf B^n|^2\right)$ be the field energy, summed over all grid
points of every component in a periodic box. With the box closure the field energy obeys the discrete Poynting
theorem
\begin{equation}
W^{n+1} - W^n = -\D\sum\left(j_x\,\mu_tE_x + j_y\,\tilde E_y + j_z\,\tilde E_z\right),
\label{eq:poynting}
\end{equation}
where $\tilde E_y$ and $\tilde E_z$ are averages of the transverse electric field over the $(x,t)$ cell that differ
from $\mu_x\mu_tE_y$, $\mu_x\mu_tE_z$ by $O(\D^2)$ (Theorem~\ref{thm:energy} and its proof in \ref{app:proof}). In
vacuum the field energy is therefore conserved exactly, and the work done by the currents is a second-order
approximation of $-\tau\sum\mathbf j\cdot\mathbf E$. A random 3D test with currents confirms (\ref{eq:poynting}) to
round-off (script \texttt{checks/poynting3d.py}). This exact energy balance distinguishes the box closure from the
characteristic one: its one-step matrix is unitary in the energy norm (Fig.~\ref{fig:gain}), so no transient growth
is possible. Box schemes share this property as prototypes of multisymplectic integrators
\cite{BridgesReich2001,AscherMcLachlan2004}.

\subsection{Dispersion relation}
For a plane wave $\exp(ik_xx + ik_yy + ik_zz - i\omega t)$ the operators become $\mu_x\to C_x = \cos\theta_x$,
$\delta_x \to iK_x$ with $K_x = (2/\D)\sin\theta_x$, $\theta_x = k_x\D/2$, $\mu_t\to C_t = \cos(\omega\tau/2)$,
$\delta_t\to -i\Omega$ with $\Omega = (2/\tau)\sin(\omega\tau/2)$, and $\delta_{y,z}\to iK_{y,z}$,
$K_y = (2/h_y)\sin(k_yh_y/2)$. For the TE polarisation $(E_x,E_y,B_z)$ with $k_z=0$,
(\ref{eq:avgx})--(\ref{eq:avgz}) with $\bEx = C_xC_tE_x$ give
\begin{equation}
\Omega E_x = -K_yC_tB_z,\quad \Omega C_xE_y = K_xC_tB_z,\quad
\Omega C_xB_z = -K_yC_xC_tE_x + K_xC_tE_y ,
\end{equation}
hence $\Omega^2C_x^2 = (K_y^2C_x^2 + K_x^2)C_t^2$, i.e.
\begin{equation}
\tan^2\frac{\omega\tau}{2} = \tan^2\frac{k_x\D}{2} + \frac{\D^2}{4}\lambda_\perp,\qquad
\lambda_\perp = K_y^2 + K_z^2 ,
\label{eq:disp}
\end{equation}
and the same for TM; $\omega = 0$ is the static solution constrained by the Gauss law. In general geometry
$\lambda_\perp$ is an eigenvalue of the non-negative operator $-L$, $L = \delta_y\delta_y + \delta_z\delta_z$
(Sec.~\ref{sec:rz}).

\begin{figure}[t]
\centering
\resizebox{0.55\textwidth}{!}{\input{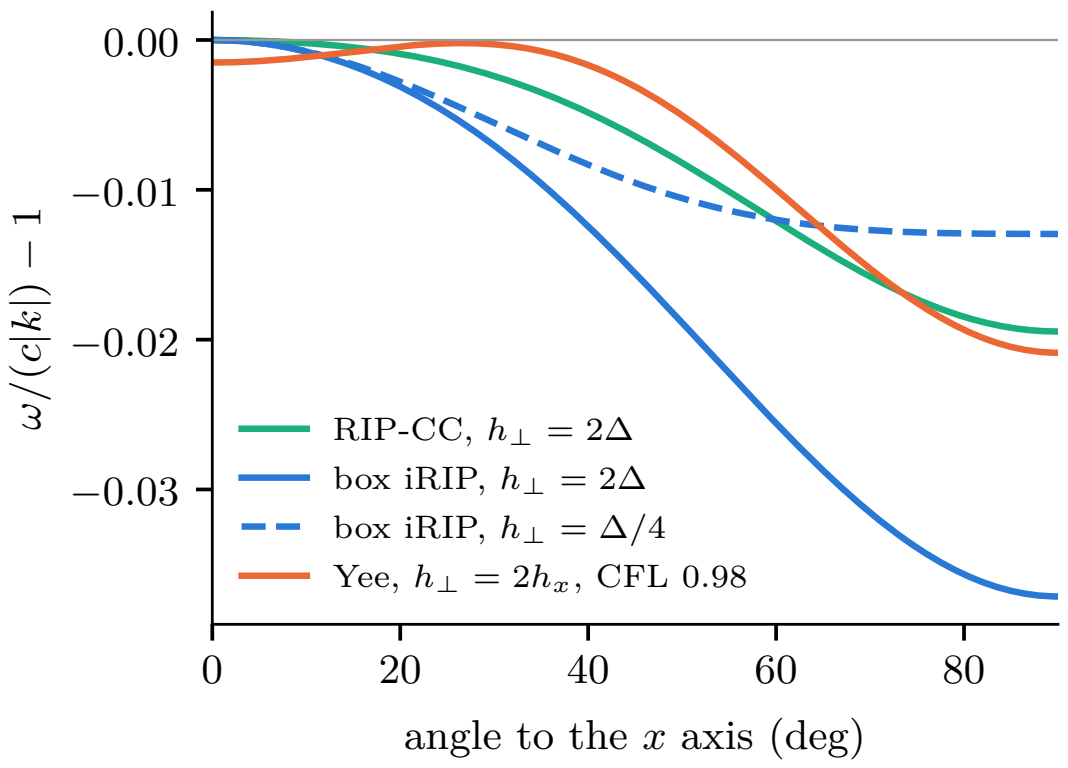}}
\caption{Relative phase velocity error $\omega/(c|k|)-1$ against the propagation angle for $|k| = 2\pi/(16\D)$:
RIP-CC ($h_\perp = 2\D$), box iRIP ($h_\perp = 2\D$ and $\D/4$), and Yee ($h_x = \D$, $h_\perp = 2h_x$,
Courant number 0.98).}
\label{fig:disp}
\end{figure}

Every real $(k_x,\lambda_\perp)$ gives a real $\omega$, so the scheme is unconditionally stable. For $k_\perp = 0$,
$\omega = k_x$: there is no dispersion along $x$ on any transverse grid. Since $\tan$ is monotonic on
$[0,\pi/2)$, $\omega \ge k_x$ for all modes, and particles moving along $x$ at $v<c$ have no first-order Cherenkov
resonance $\omega = k_xv$. The margin is small near the Nyquist wavenumber, where $C_x\to0$ switches off the transverse
coupling: for $\tau^2\lambda_\perp\ll1$, $(\omega-k_x)\tau \approx \frac{\tau^2\lambda_\perp}{4}\cos^3\theta_x/\sin\theta_x$,
which vanishes as $(\pi-k_x\D)^3$. Particles with $v\to c$ are then nearly resonant with grid-scale longitudinal
modes, which may contribute to the slow aliased instability of Sec.~\ref{sec:nci}. For oblique waves the relative
phase error is second order in $k_\perp\D$, a Crank--Nicolson lag (Fig.~\ref{fig:disp}). For a laser of wavelength
$\lambda_0 = 0.8\,\mu$m at $\D = \lambda_0/32$ the resulting group-velocity error is about $10^{-6}$ for a waist of
$20\,\mu$m and $2\times10^{-5}$ for $5\,\mu$m, about one per cent of the physical correction $1-v_g$. Because the
conservation of the Gauss law leaves the closure free, the closure can also be optimised for oblique waves without
losing charge conservation (\ref{app:opt}).

\subsection{Plasma}
With a cold-fluid current advanced by leapfrog, the $k=0$ mode is the Langmuir oscillation
$E_x^{n+1} = E_x^n - \tau j_x^{n+1/2}$, $j^{n+1/2} = j^{n-1/2} + \tau\omega_p^2E_x^n$, stable for
$\omega_p\tau<2$. A von Neumann analysis of the full system (fields with the box closure and a cold-fluid
current) over all $(k_x,k_y,k_z)$ gives the same bound independently of $\D/h_\perp$ (tested up to
$\D/h_\perp = 8$). This is a numerical result; we do not give a proof. Unlike (\ref{eq:cfl}), the plasma frequency
does not restrict the transverse resolution.

\subsection{Summary of the closures}
Table~\ref{tab:closures} summarises the closures. RIP-CC is explicit and conserves the Gauss law but keeps the
transverse stability limit. The characteristic closure is implicit but shows transient growth and conserves only a
modified Gauss law. The box closure conserves both the Gauss law and the field energy and has no stability limit.

\begin{table}[t]
\centering
\caption{Closures of the RIP step: the longitudinal field $\bEx$ in the transverse sources (\ref{eq:sources})
($\bBx$ analogous).}
\label{tab:closures}
\small\begin{tabular}{>{\raggedright\arraybackslash}p{2.6cm}>{\raggedright\arraybackslash}p{5.4cm}>{\raggedright\arraybackslash}p{4.0cm}}
\toprule
closure & $\bEx$ at $(i+\frac12,n+\frac12)$ & properties\\
\midrule
two-chain \cite{Pukhov2020} & $\mu_x E_x^{n+1/2}$ from a second field set & Gauss law not conserved\\
RIP-CC (Sec.~\ref{sec:ripcc}) & $\mu_x E_x^*$, $E_x^* = E_x^n + \frac{\D}{2}(\delta_yB_z^n-\delta_zB_y^n-j_x)$ & explicit; Gauss exact; $h_\perp > \D$\\
characteristic & $\frac12(E_x(i{+}1,n{+}1)+E_x(i,n))$ for $T^+$, $\frac12(E_x(i,n{+}1)+E_x(i{+}1,n))$ for $T^-$ & implicit; transient growth; modified Gauss law\\
box (Sec.~\ref{sec:box}) & $\mu_x\mu_tE_x$ & implicit; energy and Gauss exact; no Courant limit\\
\bottomrule
\end{tabular}
\end{table}

\section{Gauss-exact current filter}
\label{sec:filter}
Smoothing $\mathbf j$ and $\rho$ independently breaks the continuity equation. Conservation of the Gauss law only
requires the filtered current to satisfy the continuity equation with the filtered charge, for any closure and
geometry. Filters of the form $S = 1 + aGD$ on $\mathbf j$ and $T = 1 + aDG$ on $\rho$, where $D$ is the discrete
divergence and $G = -D^{\rm T}$ the discrete gradient, satisfy $DS = TD$ identically, so the Gauss law stays exact for
any boundary condition. Such a filter changes only the curl-free part of $\mathbf j$ while $\rho$ is smoothed. For a
drifting plasma, $\mathbf j = \mathbf v\rho$ then no longer holds at the grid scale, and a relativistic drift becomes
unstable (Sec.~\ref{sec:nci}). VLPL therefore smooths every current component like $\rho$, one direction $a$ at a time:
the component along $a$ by $S_a = 1 + \frac{h_a^2}{4}\,\delta_a(\delta_a\,\cdot)$, which gives
$\delta_a S_a j_a = T_a\delta_a j_a$, and the other components by the binomial filter $T_a$ itself, which commutes with
their differences. In the interior every component then receives the binomial $(1,2,1)/4$ along every axis, as in
FBPIC, and the Gauss law holds to round-off on every boundary and domain decomposition. In quasi-cylindrical geometry
(Sec.~\ref{sec:rz}) the radial step is $T = 1 + a_mD_mG_m$ on $\rho$ and $j_x$ and $S = 1 + a_mG_mD_m$ on
$(j_r, j_\phi)$, with $a_m = 1/\lambda_{\max,m}$.

The price is that grid-scale transverse currents are smoothed too: harmonic $N$ of a laser is damped by
$\cos^2(Nk_0h/2)$ per pass. For overdense targets, where this matters, VLPL also provides a \emph{projection filter}
that changes only the curl-free part of $\mathbf j$, $\mathbf j' = \mathbf j + G\psi$ with $\psi$ chosen to smooth the
Gauss law; it radiates nothing but must not be used with relativistic electrons. The runs of Sec.~\ref{sec:results}
use two passes where a filter is used, except the streaming-plasma tests of Sec.~\ref{sec:nci} and the bubble
benchmark, which compare with FBPIC's one-pass filter and use one pass.

\section{Solution of the implicit system}
\label{sec:solve}

The box closure makes the step implicit in $X = E_x^{n+1}$ and $Y = B_x^{n+1}$ only: the transverse fields follow
explicitly once $X$ and $Y$ are known. Because the step is linear, $X$ enters the transverse fields through
$\bEx = \frac12\mu_xE_x^n + \frac12\mu_xX$, and inserting the transport and the corrector (\ref{eq:corrE}) gives
\begin{equation}
\left(I - \frac{\D^2}{4}\,\mu_x^2 L\right)X = R_E,\qquad
\left(I - \frac{\D^2}{4}\,\mu_x^2 L'\right)Y = R_B,
\label{eq:system}
\end{equation}
where $\mu_x^2f_i = \frac14(f_{i-1}+2f_i+f_{i+1})$, $L = \delta_y\delta_y+\delta_z\delta_z$ on the $E_x$ points, $L'$
the same operator on the $B_x$ points, and $R_E,R_B$ are the $E_x,B_x$ produced by the explicit step with $X = Y = 0$
in the closure. The two systems are decoupled (TM and TE). A time step therefore consists of an explicit pass of the
RIP-CC transport and corrector with $\bEx = \frac12\mu_xE_x^n$, $\bBx=\frac12\mu_xB_x^n$, which gives $R_E,R_B$; the
solution of (\ref{eq:system}); and a second pass with the full box closure. The corrector of the second pass reproduces
$X$ and $Y$ to the round-off of the solve, and keeping its values keeps the Gauss law exact.

The operator $-L$ is symmetric and non-negative (in the weighted inner product of Sec.~\ref{sec:rz} in cylindrical
geometry). In its eigenbasis, with eigenvalue $\lambda$, (\ref{eq:system}) becomes a tridiagonal system along $x$,
\begin{equation}
\frac{\kappa^2}{4}X_{i-1} + \left(1+\frac{\kappa^2}{2}\right)X_i + \frac{\kappa^2}{4}X_{i+1} = R_i,\qquad
\kappa^2 = \frac{\D^2\lambda}{4},
\end{equation}
which is strictly diagonally dominant and symmetric positive definite. With periodic or conducting transverse
boundaries in 3D, a discrete Fourier or sine transform in $y$ and $z$ diagonalises $L$, and each transverse mode
needs one (cyclic) Thomas solve along $x$. In quasi-cylindrical geometry $L_m$ is a fixed $N_r\times N_r$ matrix per
azimuthal mode, also on a stretched radial grid or with a radial absorber; it is diagonalised once, and each step
needs two dense transforms per slice and mode ($O(N_r^2)$, the same order as the Hankel transforms of FBPIC
\cite{Lehe2016}) and batched tridiagonal solves. Absorbing (PML) layers in $y$ and $z$ keep $L$ a sum of
one-dimensional operators, so a precomputed dense eigenbasis per absorbing axis replaces the Fourier transform;
non-separable grids can use preconditioned conjugate gradients. For a domain decomposition along $x$, a partition
(SPIKE-type) method \cite{Polizzi2006} solves the system exactly with local Thomas solves and a small reduced system of
the interface values. The transverse cost is that of two scalar Helmholtz-type solves per step, independent of the
time step. Measured costs in VLPL are given in \ref{app:impl}.

\section{Quasi-cylindrical geometry}
\label{sec:rz}

\subsection{Fields per azimuthal mode}
We keep $x$ as the longitudinal axis and expand
$F(x,r,\theta) = F_0(x,r) + 2\,\mathrm{Re}\sum_{m=1}^{N_m-1}F_m(x,r)e^{im\theta}$ \cite{Lifschitz2009,Lehe2016}.
The RIP staggering maps $y\to r$, $z\to\theta$ (Table~\ref{tab:rzgrid}): $E_x, E_\theta, B_r$ at the nodes $r_j = jh_r$
and $E_r, B_\theta, B_x$ at $r_{j+1/2}$; the pairs $(E_r,B_\theta)$ and $(E_\theta,B_r)$ are transported as
$(E_y,B_z)$ and $(E_z,B_y)$, and $\partial_\theta\to im$. The transverse operators of mode $m$ are the finite-volume
forms
\begin{align}
(\nabla\times\mathbf B)_x &= \frac{1}{r_j}\frac{r_{j+1/2}B_{\theta,j+1/2} - r_{j-1/2}B_{\theta,j-1/2}}{h_r} - \frac{im}{r_j}B_{r,j},\\
(\nabla\times\mathbf E)_x &= \frac{1}{r_{j+1/2}}\frac{r_{j+1}E_{\theta,j+1} - r_jE_{\theta,j}}{h_r} - \frac{im}{r_{j+1/2}}E_{r,j+1/2},
\end{align}
and $\partial_rB_x$, $(im/r)B_x$, $\partial_rE_x$, $(im/r)E_x$ in the transverse sources. On the axis, for $m=0$,
$E_\theta = B_r = 0$ and $(\nabla\times\mathbf B)_x|_0 = 4B_{\theta,1/2}/h_r$; for $m\ge1$, $E_x(0) = 0$. For every $m$
the on-axis $E_\theta,B_r$ are not dynamic unknowns. For $m=1$ the particles need them (the field on the axis is
transverse, $E_{\theta,1} = iE_{r,1}$), so they are obtained from one-sided rules, but they must not feed back into the
field step, or the energy conservation is lost. With the area weights $r_jh_r$ ($h_r^2/8$ on the axis) and
$r_{j+1/2}h_r$ the two curl operators are adjoint, $-L_m$ is self-adjoint and non-negative, and the conservation of the
Gauss law and of the energy holds mode by mode. The same holds on a radial grid that is uniform near the axis and
stretched outward, with the weights $A_j = (r_{j+1/2}^2 - r_{j-1/2}^2)/2$ at the nodes and $r_{j+1/2}\Delta_{j+1/2}$ at
the half nodes.

\begin{table}[t]
\centering
\caption{Positions on the quasi-cylindrical grid (longitudinal index $i$, radial index $j$).}
\label{tab:rzgrid}
\begin{tabular}{ll}
\toprule
quantity & position\\
\midrule
$E_x$, $j_x$, $E_\theta$, $B_r$ & $(i, r_j)$\\
$E_r$, $B_\theta$, $B_x$ & $(i, r_{j+1/2})$\\
$\rho$, $j_\theta$ & $(i+\frac12, r_j)$\\
$j_r$ & $(i+\frac12, r_{j+1/2})$\\
\bottomrule
\end{tabular}
\end{table}

\subsection{Explicit and implicit closures per mode}
The explicit closure is stable for $\D^2\,(\lambda_{\max}(-L_m) + \omega_p^2)/4 < 1$ for every $m$, the analogue of
(\ref{eq:cfl}). Near the axis the azimuthal term $m^2/r^2$ dominates: for $m\ge1$, $\lambda_{\max}$ is set by the first
$B_x$ point, $r = h_r/2$, and grows as $\approx(4m^2+2)/h_r^2$, so that RIP-CC needs $h_r\gtrsim m\,c\tau$. The exact
largest eigenvalues of $-L_m$ give $h_r \ge 1.10,\ 1.26,\ 2.13,\ 3.08,\ 4.06\ c\tau$ for $m = 0,\dots,4$. For $m = 1$
the largest eigenvalue, $\lambda h_r^2 = 6.365$, lies above the band edge 4 and belongs to a transverse-electric state
bound to the axis cell; the box closure keeps it as a stable oscillation, which the particles must not drive
(Sec.~\ref{sec:rzdep}). On the grids of typical laser-wakefield simulations ($h_r\approx 5$--$8\,c\tau$, $N_m\le 3$)
RIP-CC is usable in RZ; many modes or fine radial cells near the axis require the implicit closure.

With the box closure, (\ref{eq:system}) becomes $(I - \frac{\D^2}{4}\mu_x^2L_m)X = R$ per mode. $L_m$ is a fixed
real tridiagonal $N_r\times N_r$ matrix, also on a stretched grid; it is symmetrised by a diagonal similarity
transform and diagonalised once at the start. Each step then needs two dense radial transforms per slice and mode and
one tridiagonal solve along $x$ per radial eigenmode, distributed over the ranks along $x$ by the partition method of
Sec.~\ref{sec:solve}. There is no stability limit in $m$ or in $\D/h_r$. The one-step matrices of a radial line
confirm this: for $m = 0,1,3,20,50$ and $\D/h_r$ up to 10 the energy norm of $M^n$ never exceeds one, the Gauss law and
$\nabla\cdot\mathbf B$ are conserved to round-off, and the dispersion relation (\ref{eq:disp}) holds with the discrete
radial eigenvalues $\lambda$ of $-L_m$. The radial discretisation is second order and uniform in $m$, and the phase
error is set by $k_\perp\D$, not by $m$ or $h_r$ (Table~\ref{tab:rzphase}). The characteristic closure has a 1.4--4
times smaller phase error, at the price of transient growth and of no exact energy balance (Fig.~\ref{fig:gain}).

\begin{table}[t]
\centering
\caption{Relative phase error $\delta\omega/\omega$ of the lowest guided mode of azimuthal order $m$ in a
conducting guide of radius $R = 5\lambda_0$, $\lambda_0 = 24\D$, $h_r = \D$.}
\label{tab:rzphase}
\small\setlength{\tabcolsep}{3pt}\begin{tabular}{lccccc}
\toprule
$m$ & 0 & 1 & 5 & 20 & 50\\
\midrule
box iRIP & $-6.6\times10^{-5}$ & $-1.7\times10^{-4}$ & $-8.5\times10^{-4}$ & $-5.9\times10^{-3}$ & $-2.2\times10^{-2}$\\
charact. & $-1.7\times10^{-5}$ & $-4.4\times10^{-5}$ & $-2.4\times10^{-4}$ & $-2.6\times10^{-3}$ & $-1.6\times10^{-2}$\\
\bottomrule
\end{tabular}
\end{table}

\subsection{Charge-conserving deposition per mode}
\label{sec:rzdep}
Particles stay Cartesian; $r$ and $\theta$ are used only inside the gather and the deposition. A particle of
weight $qw$ moving from $(x_0,r_0,\theta_0)$ to $(x_1,r_1,\theta_1)$ contributes to mode $m$ the charge
$qw\,W e$ with $W = S_x S_r$ and $e = e^{-im\theta}$. The change splits exactly as
\begin{equation}
\Delta(We) = (\Delta W)\,\bar e + \bar W\,\Delta e,\qquad \bar e = \tfrac12(e_0+e_1),\quad \bar W = \tfrac12(W_0+W_1).
\label{eq:rzsplit}
\end{equation}
The first term is split into fluxes through the $x$ faces and the radial surfaces by the two-dimensional
Esirkepov rule in $(x,r)$ \cite{Esirkepov2001}, each multiplied by $\bar e$; this gives $j_x$ (divided by the
annulus area) and $j_r$ (divided by $2\pi r_{j+1/2}h_x\tau$). The second term is balanced by the azimuthal current,
\begin{equation}
j_{\theta,m} = \frac{i\,r_j\,qw\,\bar W\,(e_1-e_0)}{m\,\tau\,V_j}\quad(m\ge1),\qquad
j_{\theta,0} = \frac{qw\,v_\theta\,S}{V_j},
\end{equation}
which tends to $qv_\theta Se^{-im\theta}$ for $\tau\to0$ (cf.\ \cite{Davidson2015}). Then
$\delta_t\rho_m + \nabla_m\cdot\mathbf j_m = 0$ holds at every charge node, and by (\ref{eq:gausscons}) the Gauss law
of every mode is conserved exactly for both closures, without any current correction. A move longer than one cell,
which is common with the implicit closure ($c\tau > h_r$), is split into equal straight Cartesian segments; each
segment conserves charge, so the sum does.

\paragraph{The axis} Plain splines would deposit a uniform density $n$ as $\frac43 n$ (linear) or $\frac{13}{8}n$
(quadratic) on the axis node, because their assignment volume of the axis node differs from the solver's
$\pi h_r^2/4$, and a moving window would show a spurious line of excess density on the axis. To avoid this, VLPL
deposits in a monotone mapped radial coordinate, $\xi = j + u + b_ju(1-u)$ in cell $j$ ($u$ the fractional position), with the
coefficients $b_j$ chosen such that a uniform density is deposited exactly on every node (density-conserving
shape factors in the sense of \cite{Ruyten1993}; $b_j = 1/[2(2j+1)]$ for linear weights on a uniform grid).
Because the map is monotone, the Esirkepov fluxes in $\xi$ remain exactly charge conserving. Particles are loaded
at Gauss--Legendre points in $r$, so that the initial charge equals $qn$ on every node. With this deposition the
density on the axis ahead of the laser equals $n_e$ to $10^{-3}$, and no line of excess density appears. Quadratic weights are folded
across the axis with the parity $(-1)^m$ of the mode, at charge level, so that the folded fluxes still balance the
folded charges node by node.

\paragraph{The first cell of mode 1} For $m = 1$ the transverse current splits into $J_+ = j_r - ij_\theta$, regular on
the axis (the Cartesian $j_y, j_z$), and $J_- = j_r + ij_\theta$, which must vanish as $r^2$. The deposition, exact
for point particles, fills $J_-$ in the first cell at the size of $J_+$. This sub-cell structure, which a Cartesian
grid of the same resolution cannot hold, drives the bound state of mode 1. We remove it by a shift of $j_r(r_{1/2})$
and $j_\theta(r_1)$ of mode 1 that leaves the discrete divergence unchanged, so that the charge, the continuity
equation and the Gauss law of every mode stay exact. The gather uses the transposed shift of $E_r$, $E_\theta$ in the
first cell, so that the work of the shifted current on the field equals the work of the field on the particles. In a
test with an electron bunch trapped on the axis, the bound state then carries less than one per cent of the
near-axis power of $E_\theta$ in mode 1 (81\% without the shift), and the remaining field agrees with a 3D run to a
few per cent. In addition, $j_x$ of the modes $m\ge1$ is zero on the axis node, as $E_x$. The current filter of
Sec.~\ref{sec:filter} uses the operators $D_m$, $G_m$ of mode $m$ in its radial step.

\section{Numerical tests}
\label{sec:results}

\subsection{The code VLPL}
\label{sec:vlpl}
All results of this section were obtained with VLPL, a particle-in-cell code written in C++17. It comes in four
variants that share the particle, boundary and diagnostic modules: VLPL-RIP (3D Cartesian, RIP-CC), VLPL-iRIP (3D
Cartesian, box iRIP), VLPL-RZ (quasi-cylindrical, RIP-CC) and VLPL-iRZ (quasi-cylindrical, box iRIP). The same
source runs on CPUs (OpenMP) and NVIDIA GPUs (CUDA), with MPI domain decomposition. The current is deposited with the
Esirkepov scheme on the charge grid, and particles gather each field component at its own staggered position.
Boundaries include periodic and open boundaries, absorbing layers, conducting walls and a moving window; in all of
them the Gauss law is kept at round-off, also while plasma enters and leaves the window. The code is verified by
about 400 automated checks against exact or analytic references and conservation laws. Implementation details are
given in \ref{app:impl}.

\subsection{Vacuum and conservation (Cartesian 3D)}
\begin{figure}[t]
\centering
\resizebox{\textwidth}{!}{\input{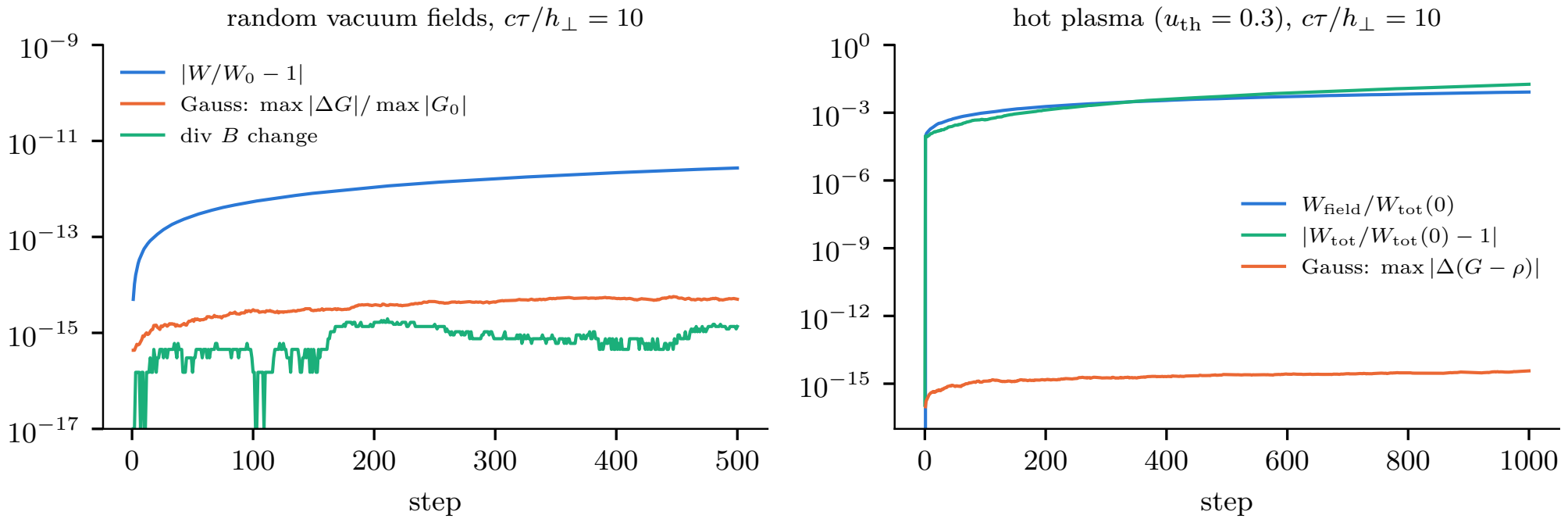}}
\caption{Box iRIP in VLPL-iRIP, Cartesian 3D, $c\tau/h_\perp = 10$. Left: random vacuum fields ($12\times16\times10$
cells, periodic), relative change of the field energy, of the Gauss residual and of $\max|\nabla\cdot\mathbf B|$.
Right: a hot electron--positron plasma ($16\times24\times24$ cells, 8 particles per cell, linear shapes): field
energy, change of the total energy and the largest change of the Gauss residual $G-\rho$ (absolute; $\max|\rho|$ of
one species is $0.02$).}
\label{fig:energy3d}
\end{figure}

The tests use periodic Cartesian boxes with domain decomposition along $x$. A plane wave along $x$ is shifted exactly
($h_\perp = h_x/5$), single transverse modes follow (\ref{eq:disp}) to round-off, and the Langmuir frequency at
$\omega_p\tau = 1.9$ agrees with $\cos\omega\tau = 1-\omega_p^2\tau^2/2$ to about one per cent. Runs on 1, 2, 3 and 8
ranks agree to $10^{-11}$, the level set by the summation order of the deposition. Figure~\ref{fig:energy3d} shows two
cases over time. For random vacuum fields at $c\tau/h_\perp = 10$ the energy error grows only by the accumulated
round-off of the solve, to about $3\times10^{-12}$ after 500 steps, and the Gauss law and $\nabla\cdot\mathbf B$ stay
at round-off. A hot electron--positron plasma ($u_{\rm th} = 0.3$, $n = 0.02\,n_c$, $\omega_p\tau = 0.14$,
$c\tau/h_\perp = 10$, so that particles cross about three transverse cells per step) keeps the Gauss law at round-off
over 1000 steps, while its total energy grows by about 2\%. The field step conserves energy exactly, but the particle
coupling does not: the growth is the grid heating of a plasma whose Debye length is two cells along $x$.

\subsection{Numerical Cherenkov instability}
\label{sec:nci}
We repeat the streaming-plasma test of Ref.~\cite{Pukhov2020}: a neutral electron--proton plasma ($m_p = 1836\,m_e$)
drifting along $x$ with $\gamma = 10$ or 50, $\D = 0.63\,c/\omega_p$, linear shapes and four particles per cell in
2D3V periodic boxes. For comparison we use a PSATD solver configured as in FBPIC \cite{Lehe2016}: all fields
co-located, current deposited at $x^{n+1/2}$, curl-free current correction, exact wavenumbers, with or without the
one-pass binomial filter of $\mathbf j$ and $\rho$ (FBPIC's default). The same filter is applied to the RIP currents
and charge where indicated.

\begin{figure}[t]
\centering
\resizebox{\textwidth}{!}{\input{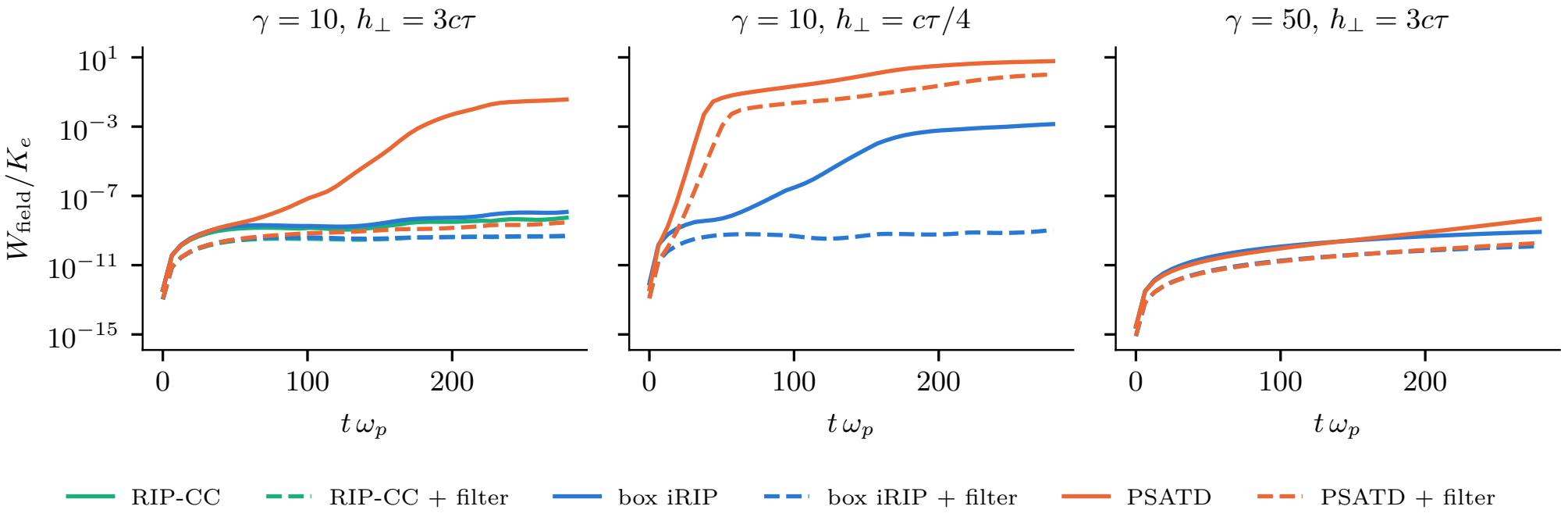}}
\caption{Field energy relative to the electron kinetic energy in the streaming-plasma test ($2$D3V, $c\tau = h_x
= 0.63\,c/\omega_p$, linear shapes). Dashed: one-pass binomial filter of $\mathbf j$ and $\rho$.}
\label{fig:nci}
\end{figure}

\begin{table}[t]
\centering
\caption{Field energy at $t = 280/\omega_p$ in units of the electron kinetic energy (Fig.~\ref{fig:nci}).}
\label{tab:nci}
\footnotesize\setlength{\tabcolsep}{3pt}\begin{tabular}{lccccc}
\toprule
case & RIP-CC & box & box + filter & PSATD & PSATD + filter\\
\midrule
$\gamma=10$, $h_\perp = 3c\tau$ & $5.5\times10^{-9}$ & $1.2\times10^{-8}$ & $5.0\times10^{-10}$ & $3.7\times10^{-2}$ & $2.9\times10^{-9}$\\
$\gamma=10$, $h_\perp = c\tau/4$ & --- & $1.4\times10^{-3}$ & $1.1\times10^{-9}$ & 6.1 & 1.0\\
$\gamma=50$, $h_\perp = 3c\tau$ & --- & $8.3\times10^{-10}$ & $1.2\times10^{-10}$ & $4.7\times10^{-9}$ & $1.9\times10^{-10}$\\
\bottomrule
\end{tabular}
\end{table}

On the coarse transverse grid ($h_\perp = 3c\tau$, up to $t = 280/\omega_p$) RIP-CC and the box iRIP stay at the
noise level without any filter, and the PSATD solver reaches the same level with its filter (Table~\ref{tab:nci}). On
the fine transverse grid, $h_\perp = c\tau/4$, which RIP-CC cannot run, the unfiltered box iRIP shows a slow aliased
instability: since $\omega\ge k_x$ the fundamental resonance is absent, but the aliases $k_x + 2\pi p/\D$ remain. The
one-pass filter removes it, and the filtered box iRIP stays at the noise level, whereas the standard PSATD solver
with the same filter is unstable on this grid. The 2D runs do not cover Galilean PSATD, which removes the NCI of a
single uniform drift by construction \cite{Lehe2016b}, finite-order PSATD, or cubic shapes; Galilean PSATD is included
in the comparison with FBPIC below.

\begin{figure}[t]
\centering
\resizebox{\textwidth}{!}{\input{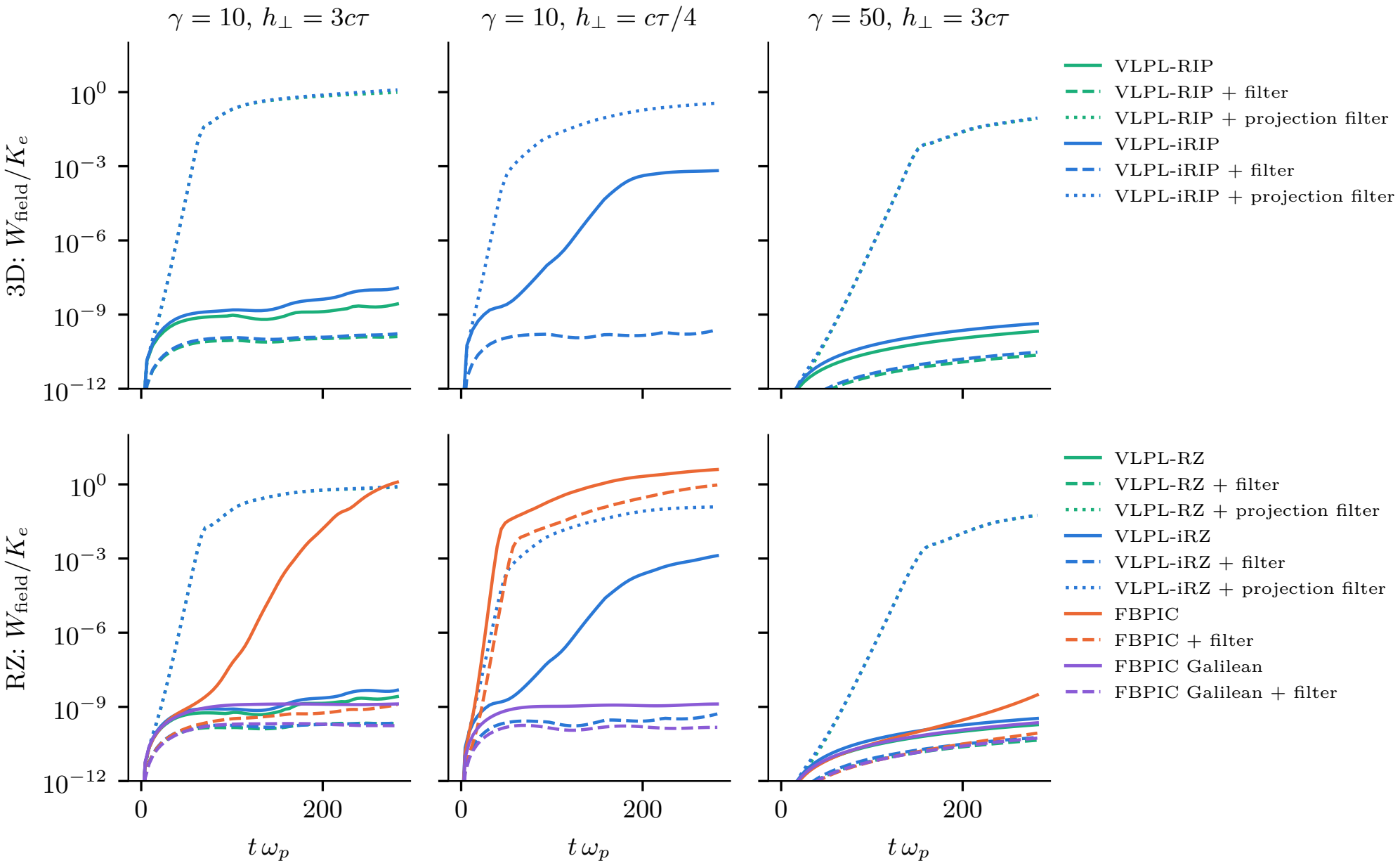}}
\caption{Streaming-plasma test in VLPL and FBPIC, field energy relative to the initial electron kinetic energy.
Top: 3D (VLPL-RIP, VLPL-iRIP); bottom: RZ, $m = 0,1$ (VLPL-RZ, VLPL-iRZ, FBPIC standard and Galilean). Solid: no
filter; dashed: with the filter (VLPL: its Gauss-exact filter of all components, one pass; FBPIC: its default
binomial filter); dotted: VLPL with a filter of the longitudinal current only (projection form, one pass).
RIP-CC cannot run at $h_\perp = c\tau/4$.}
\label{fig:ncivlpl}
\end{figure}

\paragraph{VLPL and FBPIC} We repeated the test with VLPL in 3D ($64\times32\times32$ cells with $h_\perp = 3c\tau$,
or $64\times128\times128$ with $h_\perp = c\tau/4$; 8 particles per cell, electron temperature $u_{\rm th} = 10^{-4}$)
and in RZ with $m = 0,1$ ($64\times16$ or $64\times64$ cells, $2\times2\times8$ particles per cell, conducting wall), and
with FBPIC 0.27.1 on the same RZ grids (PSATD of infinite order, $c\tau = h_x$, standard and Galilean with the
comoving velocity equal to the drift), each with and without its filter (Fig.~\ref{fig:ncivlpl},
Table~\ref{tab:ncivlpl}). Without a filter all VLPL variants reproduce the 2D results: RIP-CC and the box iRIP stay
at $10^{-10}$--$10^{-8}$ of the electron kinetic energy $K_e$ on the coarse grids, and at $h_\perp = c\tau/4$ the box
iRIP shows the slow aliased instability. With the Gauss-exact filter of Sec.~\ref{sec:filter} (one pass), all VLPL
variants stay at $10^{-11}$--$10^{-9}$ of $K_e$ on all grids, including $h_\perp = c\tau/4$, the level of FBPIC's
Galilean scheme with its filter. The standard FBPIC solver behaves as the 2D PSATD solver. A filter that smooths only
the curl-free part of $\mathbf j$ (the projection form) is unstable in every VLPL variant (dotted in
Fig.~\ref{fig:ncivlpl}): the field energy e-folds at a fraction of $\omega_p$ and saturates at $0.06$--$1.2\,K_e$. Such
a filter smooths $\rho$ and the longitudinal current but not the transverse current, so the drifting plasma no longer
carries $\mathbf j = \mathbf v\rho$ at the grid scale, and the electric force of the smoothed charge no longer cancels
the magnetic force of the unsmoothed current to $1/\gamma^2$. A filter that changes one component at a time
($S_a = 1 + \frac{h_a^2}{4}G_aD$) is unstable in 3D and stable in RZ, where its radial step smooths $j_x$ like $\rho$.
The Gauss law stays at round-off in all VLPL runs.

\begin{table}[t]
\centering
\caption{Field energy at $t = 282/\omega_p$ in units of $K_e$ in the streaming-plasma test with VLPL and FBPIC
(Fig.~\ref{fig:ncivlpl}); f: with the filter of the respective code (VLPL: the Gauss-exact filter of all components).
proj.: VLPL with the filter of the longitudinal current only (projection form), RIP-CC / box iRIP.}
\label{tab:ncivlpl}
\footnotesize\setlength{\tabcolsep}{2.5pt}\begin{tabular}{lcccccc}
\toprule
 & \multicolumn{2}{c}{$\gamma=10$, $h_\perp = 3c\tau$} & \multicolumn{2}{c}{$\gamma=10$, $h_\perp = c\tau/4$} & \multicolumn{2}{c}{$\gamma=50$, $h_\perp = 3c\tau$}\\
code & no filter & f & no filter & f & no filter & f\\
\midrule
VLPL-RIP & $2.7\times10^{-9}$ & $1.3\times10^{-10}$ & --- & --- & $2.1\times10^{-10}$ & $2.3\times10^{-11}$\\
VLPL-iRIP & $1.2\times10^{-8}$ & $1.7\times10^{-10}$ & $6.6\times10^{-4}$ & $2.5\times10^{-10}$ & $4.4\times10^{-10}$ & $3.0\times10^{-11}$\\
VLPL-RZ & $2.6\times10^{-9}$ & $2.2\times10^{-10}$ & --- & --- & $1.9\times10^{-10}$ & $4.5\times10^{-11}$\\
VLPL-iRZ & $4.8\times10^{-9}$ & $2.2\times10^{-10}$ & $1.3\times10^{-3}$ & $5.2\times10^{-10}$ & $3.4\times10^{-10}$ & $5.8\times10^{-11}$\\
proj.\ 3D & & 0.98 / 1.2 & & --- / 0.36 & & 0.085 / 0.089\\
proj.\ RZ & & 0.77 / 0.81 & & --- / 0.12 & & 0.056 / 0.056\\
FBPIC & 1.2 & $1.2\times10^{-9}$ & 4.0 & 0.94 & $3.1\times10^{-9}$ & $8.6\times10^{-11}$\\
FBPIC Gal. & $1.3\times10^{-9}$ & $1.7\times10^{-10}$ & $1.3\times10^{-9}$ & $1.5\times10^{-10}$ & $2.3\times10^{-10}$ & $5.5\times10^{-11}$\\
\bottomrule
\end{tabular}
\end{table}

\paragraph{Boosted-frame grids} In a Lorentz-boosted frame the background plasma streams through a grid that
resolves the boosted laser, for a much longer time in units of $1/\omega_p$ than in the test above. We ran 3D drift
boxes with RIP-CC on the grid of a boosted laser-wakefield simulation: $\lambda_0 = 0.8\,\mu$m resolved by 32 cells
in the lab, boosts $\gamma = 5$, 10 and 15, $h_x = c\tau = \gamma(1+\beta)\lambda_0/32$, $h_y = h_z = 1.63\,h_x$
(stability number $c^2\tau^2(h_y^{-2}+h_z^{-2}) = 0.75$), and a neutral electron--proton plasma of lab density
$10^{-3}\,n_c$ (electron thermal momenta $6\times10^{-3}\,m_ec$ along and $10^{-3}\,m_ec$ across the flow in the boosted
frame), with quadratic shapes, 12 particles per cell and periodic boxes of $128\times16\times16$ cells. The runs last
the time the plasma spends in a 300\,$\mu$m lab window, $\omega_pt' = \gamma k_pL = 74.5\,\gamma$ ($\omega_p$ of the
lab density, $t'$ the boosted time). Without a filter the field energy grows to about $2$--$3\times10^{-3}$ of the
electron drift energy. The unstable field is a grid-scale pattern along the flow, growing fastest at
$k_x\D/\pi \approx 0.7$--1. In 2D runs of the same kind the unstable modes lie where the electromagnetic branch of the
scheme meets the first alias of the plasma current, $\omega\tau = \beta(k_x\D\pm2\pi)$, so the aliased instability is
not restricted to fine transverse grids. The Gauss-exact filter removes it: two passes leave
$4\times10^{-9}$--$2\times10^{-7}$ of the drift energy, and eight passes along the flow followed by one compensating step
(response $T^8(9-8T)$, flat to $O(k_x^4)$ at the laser) leave a few $10^{-8}$; the Gauss law stays at round-off. The
boost is limited by the plasma term of the stability condition, $\omega_{p}'\tau$ with $\omega_p'^2 = \gamma\omega_p^2$
(0.14, 0.39 and 0.72 here). At $\gamma = 20$ ($\omega_p'\tau = 1.1$) the field energy reaches $0.03$--$0.3$ of the
drift energy with or without the filter, while a lab resolution of $\lambda_0/48$ ($\omega_p'\tau = 0.74$) brings it
back to $4\times10^{-9}$ with two passes. Since $\omega_p'\tau \propto \gamma^{3/2}$ at fixed lab resolution,
$\omega_p'\tau \lesssim 0.75$ sets the largest useful boost, here $\gamma\approx15$ at $\lambda_0/32$.

\subsection{Non-uniform transverse grids}
\begin{figure}[t]
\centering
\resizebox{\textwidth}{!}{\input{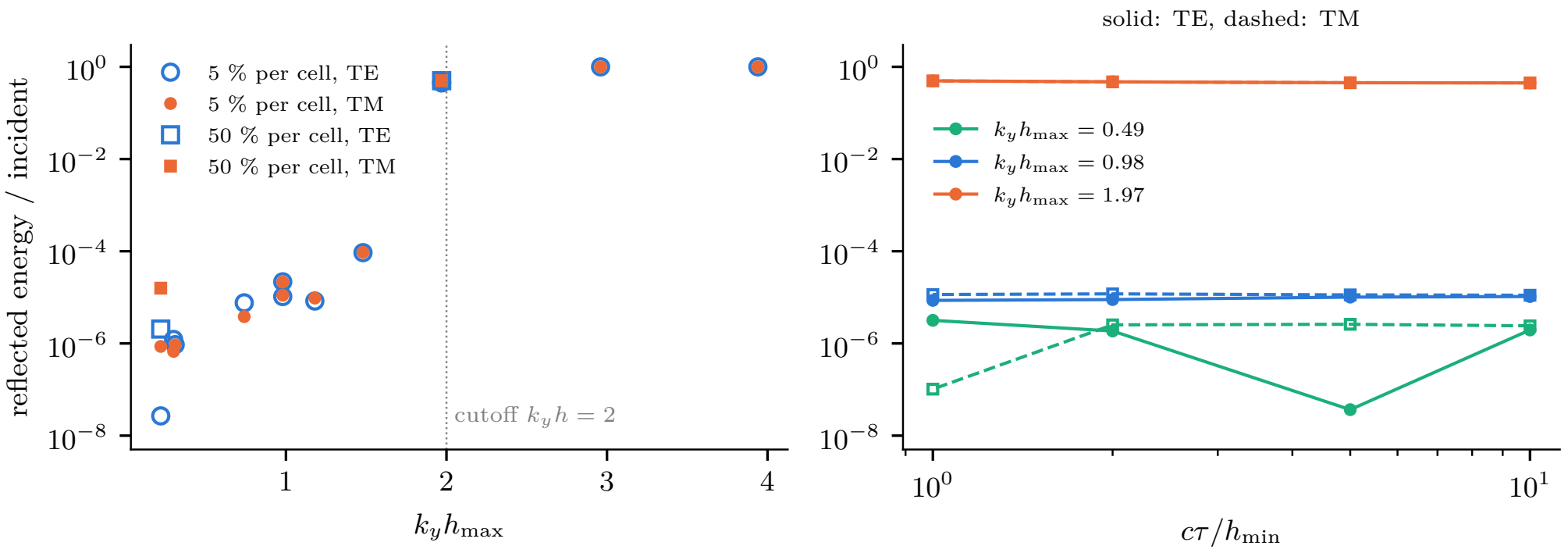}}
\caption{Reflection of a wave packet running from a fine transverse grid ($h_{\min} = 0.1\,c\tau$) into a
stretched one (box iRIP, 2D slice, energies at the end of the run relative to the incident energy; values below
$10^{-8}$, the noise floor, are drawn at $10^{-8}$). Left: against $k_yh_{\max}$ for stretches of 5\% and 50\% per
cell, $c\tau/h_{\min} = 10$. Right: against $c\tau/h_{\min}$ on a fixed grid ($h$ from $0.1$ to $1$, $70^\circ$) for
three wavelengths.}
\label{fig:stretch}
\end{figure}

Near the axis of an RZ grid, or around a narrow beam, the transverse cells can be much smaller than $c\tau$ and grow
outward. A wave packet sent from a fine region ($h = 0.1\,c\tau$) into a stretched region shows that the box scheme
conserves energy on such grids and adds no reflection of its own (Fig.~\ref{fig:stretch}): resolved waves
($k_yh_{\max}\lesssim1.2$) are reflected by $10^{-8}$--$10^{-5}$ for a stretch of 5\% per cell, independently of
$c\tau/h_{\min}$. Waves near the grid cutoff $k_yh = 2$ are reflected by about one half and beyond it completely, as
on any grid; the rule is spatial, $k_\perp h\lesssim1$ wherever radiation must leave the box.

\subsection{Quasi-cylindrical tests}
\begin{figure}[t]
\centering
\resizebox{\textwidth}{!}{\input{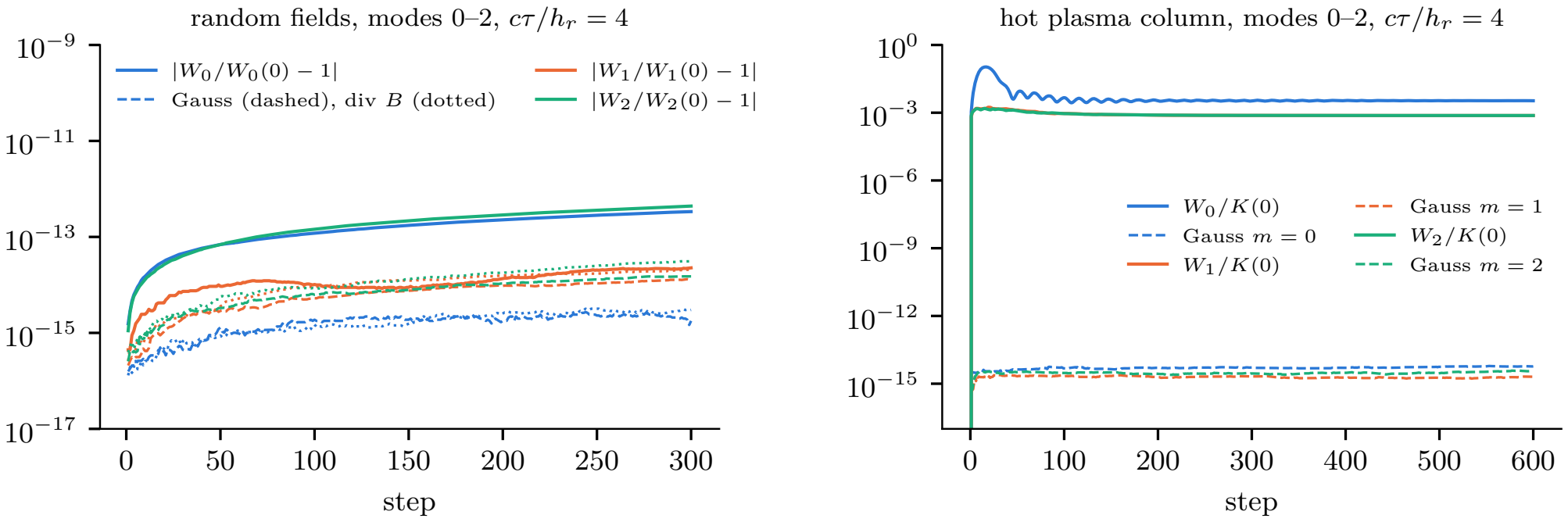}}
\caption{Box iRIP in VLPL-iRZ, modes $m = 0,1,2$, $c\tau/h_r = 4$ ($N_z\times N_r = 16\times20$ and $16\times24$,
periodic in $x$, conducting wall). Left: random fields, relative change of the energy of each mode (solid), of the
Gauss residual (dashed) and of $\nabla\cdot\mathbf B$ (dotted) of each mode. Right: hot plasma column, field
energy of each mode relative to the initial kinetic energy, and the largest change of the Gauss residual of each
mode relative to $\max|\rho_e|$.}
\label{fig:energyrz}
\end{figure}

In RZ, the guided TM$_{01}$ and TE$_{11}$ modes of a conducting cylinder follow the Bessel roots through
(\ref{eq:disp}) to a few $10^{-5}$ or better with the box iRIP. A hot plasma in modes $0$--$2$ with particles crossing several
radial cells per step keeps the Gauss law of every mode at round-off (RIP-CC and box iRIP, linear and quadratic
weights), the Langmuir frequency agrees with the leapfrog law to about one per cent, and a Gaussian laser pulse
reproduces the paraxial on-axis fluence to $10^{-3}$. On a stretched radial grid ($h_r$ from $0.05$ to $0.4$ at 12\%
per cell, $\D = 8h_{r,\min}$) the box iRIP conserves the energy to round-off, and a pulse leaving the fine region
returns less than $10^{-6}$ of its energy. Figure~\ref{fig:energyrz} follows random fields and a hot plasma column per
mode over time. The energy of each mode changes only by the accumulated round-off of the solve, and the Gauss law and
$\nabla\cdot\mathbf B$ of each mode stay at round-off. In the plasma column (electrons with $u_{\rm th} = 0.3$ and a
drift $u_x = 0.1$, ions of mass 10, $\omega_p\tau = 0.2$), almost all electrons cross several radial cells per step and
are absorbed by the conducting wall within 600 steps, and the Gauss residual of every mode stays at round-off.

\subsection{Laser wakefield acceleration}
\begin{figure}[t]
\centering
\resizebox{\textwidth}{!}{\input{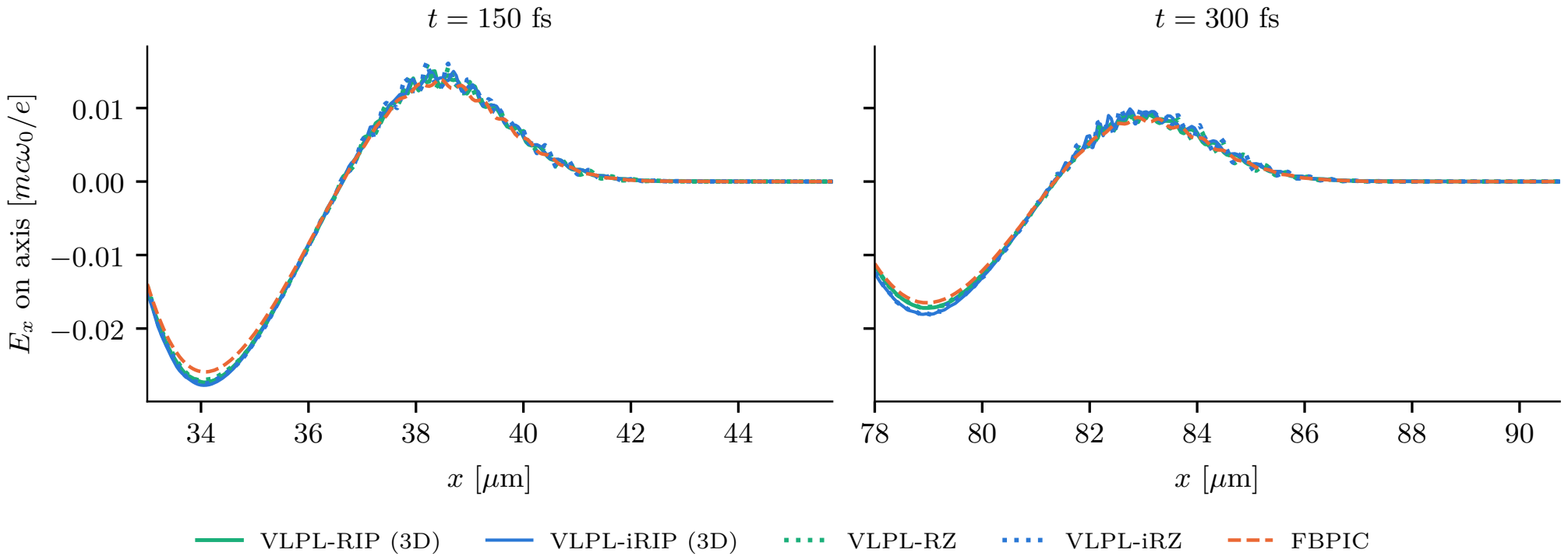}}
\caption{Laser wakefield benchmark ($a_0 = 1$, $n_e = 0.01\,n_c$): longitudinal field on the axis at 150 and
300\,fs. 3D: $E_x$ on the axis; RZ and FBPIC: $E_x$ of $m = 0$ averaged over $r\le0.5\,\mu$m.}
\label{fig:lwfa}
\end{figure}

We compare with FBPIC \cite{Lehe2016} (PSATD, two modes) for a laser wake with $a_0 = 1$,
$\lambda_0 = 0.8\,\mu$m, 10\,fs, $w_0 = 4\,\mu$m, $n_e = 0.01\,n_c$, in a moving window over 300\,fs, on FBPIC's
grid ($h_x = \lambda_0/16$, $h_r = 0.25\,\mu$m, $2\times2\times4$ particles per cell). RIP-CC in 3D (VLPL-RIP,
$256\times72\times72$ cells, $h_\perp = 0.25\,\mu$m $= 5c\tau$) reproduces the on-axis wake behind the pulse to
within about 4\% and the laser amplitude to within 2\% (Fig.~\ref{fig:lwfa}). The RZ version (VLPL-RZ, two modes,
quadratic weights) agrees with the 3D run to better than 2\% in the wake peak and with FBPIC to within about 4\% in the
near-axis wake and 3\% in the laser peak. With the box closure on the same grids (VLPL-iRIP, VLPL-iRZ) the wake departs
slowly from the RIP-CC runs, by up to 5\% at 300\,fs, and lies within 9\% of FBPIC. The direction of the deviation is
that of the larger phase error of the box closure for oblique waves. Halving $\Delta$ in RZ ($h_x = c\tau =
\lambda_0/32$, $h_r$ unchanged, FBPIC on the same grid) confirms that this is the second-order error of the closure:
the box closure then departs from RIP-CC by less than 1.5\%, and both VLPL runs lie within 3\% of FBPIC. FBPIC itself
changes by 3--5\% between $\lambda_0/16$ and $\lambda_0/32$, so on the coarse grid all three are within their own
discretisation error. When $h_\perp > c\tau$, RIP-CC is the more accurate choice; the box closure is meant for
$h_\perp \lesssim c\tau$.

\begin{figure}[t]
\centering
\resizebox{\textwidth}{!}{\input{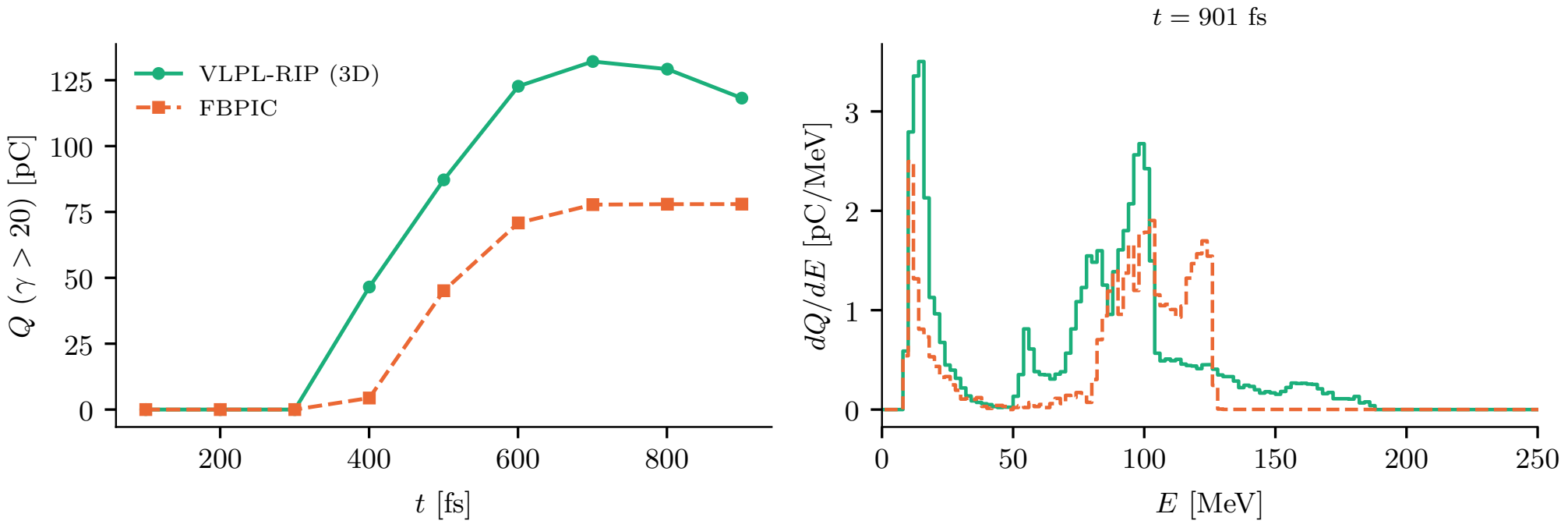}}
\caption{Bubble regime with self-injection ($a_0 = 4$, $n_e = 0.005\,n_c$): charge of the electrons with $\gamma > 20$
against time and their spectrum at 900\,fs, VLPL-RIP (3D) and FBPIC (two modes).}
\label{fig:bubble}
\end{figure}

In the strongly nonlinear bubble regime ($a_0 = 4$, $w_0 = 7.2\,\mu$m, 20\,fs, $n_e = 0.005\,n_c$, 1\,ps; VLPL-RIP in
3D with $600\times160\times160$ cells, $h_\perp = 5c\tau$, quadratic shapes; FBPIC with two modes, cubic shapes,
$2\times2\times8$ particles per cell, both with mobile protons) both codes inject electrons from the background
plasma (Fig.~\ref{fig:bubble}, Table~\ref{tab:bubblerz}). At 900\,fs VLPL-RIP has injected 118\,pC and FBPIC 78\,pC;
FBPIC's charge is converged in the number of particles. On FBPIC's grid (two modes, $h_r = 5c\tau$) VLPL-RZ and VLPL-iRZ
inject 92 and 98\,pC and FBPIC without its current filter 93\,pC, so without filtering the solvers agree to within a
few per cent. One binomial pass of the current (FBPIC's default) lowers the charge by about 15\% in both codes, and
linear instead of cubic shapes raise FBPIC's charge to 129\,pC. Self-injection in this regime thus depends on the
smoothing of the bubble back by filter and shape as much as on the field solver. The remaining difference between 3D
and RZ with RIP-CC (118 against 92\,pC, same $h_\perp$, shapes and no filter) is that between the full 3D geometry and
two azimuthal modes. Refining the radial cell of VLPL-iRZ to $h_r = 2$, 1 and $0.5\,c\tau$, which the box closure makes
possible, raises the charge from 98 to about 105\,pC, converged to one per cent at $h_r \le 2c\tau$, while the maximum
energy, set by a few leading electrons, rises from 159 to 174\,MeV. The Gauss residual of VLPL stays at round-off
relative to the background charge density while the plasma enters the window. The emittance of an externally
injected low-emittance beam on transverse grids with $h_\perp < c\tau$ (cf.\ Fig.~4 of \cite{Pukhov2020}), where the
box closure is required, is left for a separate study.

\begin{table}[t]
\centering
\caption{Bubble benchmark: electrons with $\gamma \ge 20$, charge $Q$ at 400 and 900\,fs, mean and maximum energy at
900\,fs. RZ runs with two modes, $h_x = c\tau = 0.05\,\mu$m, radius 20\,$\mu$m; VLPL with quadratic shapes, FBPIC
(PSATD) with cubic shapes unless noted (``linear'': linear shapes); ``filter'': one binomial pass of the current.}
\label{tab:bubblerz}
\small\setlength{\tabcolsep}{4pt}
\begin{tabular}{lrrrrr}
\hline
run & $h_r/c\tau$ & $Q_{400}$ [pC] & $Q_{900}$ [pC] & $\bar E$ [MeV] & $E_{\max}$ [MeV]\\
\hline
VLPL-RIP (3D) & 5 & 46.1 & 118.3 & 75.2 & 187.7\\
VLPL-RZ & 5 & 29.9 & 92.4 & 96.1 & 208.4\\
VLPL-RZ & 2 & 37.3 & 95.9 & 93.4 & 275.2\\
VLPL-iRZ & 5 & 28.2 & 98.0 & 91.1 & 158.9\\
VLPL-iRZ & 2 & 39.8 & 103.9 & 88.3 & 158.7\\
VLPL-iRZ & 1 & 41.3 & 104.7 & 87.0 & 174.5\\
VLPL-iRZ & 0.5 & 42.5 & 104.8 & 86.9 & 174.0\\
VLPL-iRZ, filter & 5 & 21.5 & 84.0 & 92.7 & 145.7\\
FBPIC, filter & 5 & 4.4 & 78.0 & 84.5 & 131.8\\
FBPIC, no filter & 5 & 21.9 & 92.8 & 79.1 & 141.6\\
FBPIC, filter, linear & 5 & 24.7 & 129.1 & 61.8 & 135.8\\
\hline
\end{tabular}
\end{table}

\subsection{Many azimuthal modes}
\label{sec:nm}
\begin{figure}[t]
\centering
\resizebox{\textwidth}{!}{\input{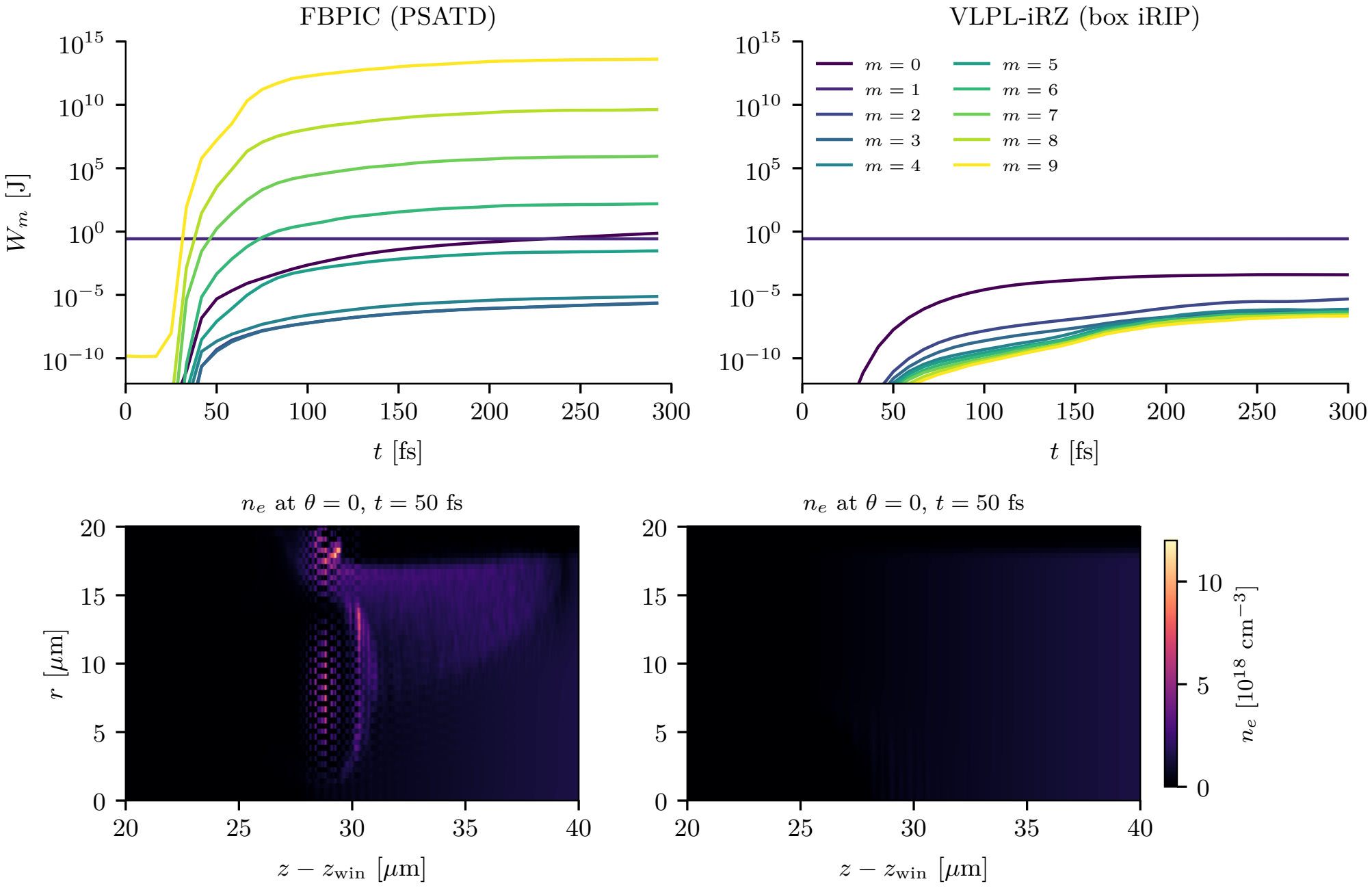}}
\caption{FBPIC's laser-wakefield example with $N_m = 10$ azimuthal modes ($p_\theta = 40$). Top: field energy of
each mode against time in FBPIC (PSATD, default filter) and in VLPL-iRZ (box iRIP, Gauss-exact filter of all
components). Bottom: electron density in the plane $\theta = 0$ near $t = 50$\,fs, at the start of the density ramp
ahead of the laser.}
\label{fig:b7}
\end{figure}

Quasi-cylindrical simulations with many modes are needed whenever the azimuthal symmetry is broken strongly: off-axis
or tilted drivers, hosing, higher-order laser modes, or focused harmonics (Sec.~\ref{sec:concl}). We use FBPIC's
laser-wakefield example ($a_0 = 4$, $w_0 = 5\,\mu$m, 16\,fs, $n_e = 4\times10^{18}$\,cm$^{-3}$ with a 40\,$\mu$m ramp,
$h_x = c\tau = 0.05\,\mu$m, $h_r = 0.4\,\mu$m $= 8c\tau$, $N_r = 50$, $2\times2\times4N_m$ particles per cell, linear
weights) and scan the number of modes $N_m$ with the box iRIP (VLPL-iRZ) and with FBPIC 0.27.1 (Table~\ref{tab:nm},
Fig.~\ref{fig:b7}). FBPIC is run with PSATD of infinite order, linear shapes, its default current filter and current
correction, no Galilean or boosted frame, a reflective boundary in $r$ and open boundaries in $z$.

\begin{table}[t]
\centering
\caption{Field energy (J) per azimuthal mode at $t\approx 300$\,fs in FBPIC's laser-wakefield example, for FBPIC
(PSATD, default current filter) and the box iRIP (VLPL-iRZ, Gauss-exact filter of all components of
Sec.~\ref{sec:filter}, two passes; all VLPL runs with the same code and filter); $p_\theta$: particles per cell in
$\theta$ ($4N_m$ unless given).}
\label{tab:nm}
\small\setlength{\tabcolsep}{4pt}\begin{tabular}{llccc}
\toprule
$N_m$ & run & $W_0$ & $W_1$ (laser) & $W_{N_m-1}$\\
\midrule
2 & FBPIC & $3.78\times10^{-4}$ & 0.268 & --\\
2 & box iRIP & $3.94\times10^{-4}$ & 0.268 & --\\
5 & FBPIC & $3.70\times10^{-4}$ & 0.268 & $1.8\times10^{-4}$ (growing)\\
5 & box iRIP & $3.92\times10^{-4}$ & 0.268 & $9.1\times10^{-7}$\\
10 & FBPIC, $p_\theta = 40, 80, 160$ & 0.73--0.88 & 0.269 & $(3.9$--$4.5)\times10^{13}$\\
10 & box iRIP, $p_\theta = 40, 80, 160$ & $3.92\times10^{-4}$ & 0.268 & $(2.1$, $1.8$, $1.8)\times10^{-7}$\\
16 & FBPIC & 1.39 & 0.269 & $2.1\times10^{35}$\\
16 & box iRIP & $3.92\times10^{-4}$ & 0.268 & $8.6\times10^{-8}$\\
\bottomrule
\end{tabular}
\end{table}

The box iRIP is stable for all $N_m$ tested, 2--16 with the laser and up to 32 without it, with and without the
current filter. Modes 0 and 1 agree with FBPIC's two-mode run to within a few per cent in energy for $N_m = 2$--16,
and the laser mode to better than one per cent. The energy in the high modes is that of the bubble's own asymmetry:
it decreases with $m$ and is converged both in $N_m$ and in the number of particles in $\theta$. With a thermal seed
($u_{\rm th} = 0.01$), no laser and $N_m = 32$, all modes $m\ge1$ stay at the same shot-noise level as the plasma enters
the moving window, and no mode grows. The Gauss law of every mode stays at round-off. In the configuration used here,
FBPIC agrees with the box iRIP at $N_m = 2$, while its highest modes grow from round-off for $N_m\gtrsim5$; at
$N_m = 10$ they disturb the wake after about 60\,fs (Fig.~\ref{fig:b7}). This growth is independent of the number of
particles in $\theta$ and also occurs without the laser; it is characterised further in \ref{app:fbpic}.

\section{Discussion and conclusions}
\label{sec:concl}

The RIP step is a family of schemes parameterised by the longitudinal fields in the transverse sources. Any closure
shared by the two transport directions conserves the Gauss law and $\nabla\cdot\mathbf B$ exactly, so the Esirkepov
deposition on the staggered charge grid makes the PIC method charge-conserving without any correction. The explicit
closure RIP-CC needs one set of fields and keeps the dispersion and the stability limit of the original solver. The
box closure removes the stability limit. It is a box scheme in the $(x,t)$ plane with an exact discrete energy
balance, zero dispersion along the characteristics, no first-order Cherenkov resonance, and stability in plasma for
$\omega_p\tau<2$ independent of the transverse resolution. Its cost is one linear solve per step for $E_x$ and $B_x$,
which reduces to tridiagonal systems along $x$ in a transverse eigenbasis and can be distributed along $x$ exactly.
Together with azimuthal modes it allows fine radial grids and many modes with a local, charge-conserving particle
coupling.

A fine transverse grid resolves the fields, not necessarily the particle orbits. With $c\tau > h_\perp$ a particle
with $v_\perp\tau > h_\perp$ crosses several transverse cells per step and samples the transverse structure at the scale
$v_\perp\tau$. Fine transverse cells therefore pay off where $v_\perp\tau < h_\perp$, as for low-divergence beams and
the near-axis fields of drivers and witness bunches, but not for sheath electrons in a bubble, whose $v_\perp$
approaches $c$. The bubble benchmark agrees with this: the self-injected charge is converged at $h_r \le 2c\tau$, and
further refinement changes only the few leading electrons.

Neither closure is free of aliased NCI. On boosted-frame grids the first alias of the drifting plasma current
resonates with the electromagnetic branch also for $h_\perp > c\tau$, and the current filter is needed there.
Open points are a linear theory of the aliased NCI of both closures and of the effect of filters, including the
instability that a filter of the longitudinal current alone causes in relativistically drifting plasmas; the
reflection of the transverse absorbing layers with the implicit solve; and the performance of the implicit solve on
GPUs at scale.

\subsection*{Beyond plasma accelerators: overdense targets and high harmonics}
The dispersionless axis can be chosen along the direction in which the most demanding radiation propagates. For
high-harmonic generation at an overdense surface this is the specular direction. At normal incidence both the
incident laser and the reflected harmonics run along $\mp x$ and are transported exactly; the reflected field leaves
through the left boundary as the outbound transport component, so the boundary absorbs it exactly and records the
reflected field and its spectrum without any further diagnostic. This geometry is axisymmetric and suits the
quasi-cylindrical version (linear polarisation: fields in odd $m$, surface deformation in even $m$). At oblique
incidence (3D) the target normal is tilted so that the specular direction is $x$: the harmonics are again exact, and
the incident laser travels at an angle $\alpha$ with the small phase error
$\delta\omega/\omega\approx-(k_0\D)^2\sin^2\alpha\,(1+\cos^2\alpha)/12$, the leading term of (\ref{eq:disp}) for
$h_\perp\to0$.

Three constraints follow from the analysis above. First, the time step and the cell along $x$ are tied,
$c\tau = h_x$, and the plasma requires $\omega_p\tau<2$, i.e.\ $h_x < \lambda_0/(\pi\sqrt{n_e/n_c})$ (e.g.\
$\lambda_0/31$ at $100\,n_c$); resolving the skin layer and the surface dynamics usually asks for less anyway. Second,
in quasi-cylindrical geometry the explicit RIP-CC needs $h_r \gtrsim m\,c\tau$ near the axis for mode $m$. The box
closure removes this limit, so the radial grid near the axis, where a coherently focused harmonic of order $N$ forms a
spot of size $\sim\lambda_0/(2N\sin\alpha)$, can be refined independently of $\tau$ and stretched outward. Third, the
phase error of the box closure for a harmonic of order $N$ at an angle $\alpha$ to $x$ is
$\delta\omega/\omega\approx-(Nk_0\D)^2\sin^2\alpha\,(1+\cos^2\alpha)/12$ to leading order, set by $c\tau$ and not by
$h_\perp$, and about four times smaller with RIP-CC at $h_\perp = \D$. For $N = 20$ and $\alpha = 20^\circ$ the exact
relation (\ref{eq:disp}) gives $-1.6\times10^{-2}$ at $\D = \lambda_0/128$ and $-4.3\times10^{-3}$ at $\lambda_0/256$,
i.e.\ 2.7\,rad over a focusing distance of $5\lambda_0$ in the latter case. The dispersion-optimised closure of
\ref{app:opt} reduces this error by 3--10 times without losing charge conservation. Closures that are both
dispersion-optimised and energy conserving, and a benchmark of coherent harmonic focusing in RZ and 3D, are left for
future work. For solid densities, an implicit, energy-conserving particle mover \cite{Chen2011,Lapenta2017} coupled to
the box closure would lift the condition $\omega_p\tau<2$ and suppress grid heating at unresolved Debye lengths; such
a mover and linear dielectric media are being developed in VLPL and will be reported separately.

\section*{Acknowledgements}
This work was supported by the Deutsche Forschungsgemeinschaft (DFG, project \mbox{PU~213/6-3}) and the
Bundesministerium f\"ur Forschung, Technologie und Raumfahrt (BMFTR, project 05P24PF2). The authors gratefully
acknowledge the Gauss Centre for Supercomputing e.V. (\url{www.gauss-centre.eu}) for funding this project (lpqed) by
providing computing time through the John von Neumann Institute for Computing (NIC) on the GCS Supercomputer JUPITER
at J\"ulich Supercomputing Centre (JSC).

\section*{Data and code availability}
The verification scripts cited in the text (\texttt{checks/*.py}), the input decks of all simulations and the data
of all figures are provided as supplementary material. The code VLPL \cite{VLPL}, including these scripts, the input decks and
the run, reduction and figure scripts (directory \texttt{bench/irip\_paper}), is open source at
\url{https://github.com/AlexMPukhov/VLPL} (release v1.0.0, doi:10.5281/zenodo.24503313).

\section*{Declaration of generative AI and AI-assisted technologies in the manuscript preparation process}
During the preparation of this work the authors used Claude (Anthropic), an AI assistant, to implement and test
parts of the code VLPL, to run and analyse the simulations, and to draft and edit the text. After using this tool,
the authors reviewed and edited the content as needed and take full responsibility for the content of the
publication.

\appendix
\section{Averaged form and conservation of the Gauss law}
\label{app:gauss}

\begin{lemma}[Averaged form]\label{lem:avg}
Let both members of each transport pair use the same $\bEx,\bBx$. Then (\ref{eq:transy})--(\ref{eq:corrB}) are
equivalent to (\ref{eq:avgx})--(\ref{eq:avgz}).
\end{lemma}
\begin{proof}
For the $y$ pair, the sum of the two equations (\ref{eq:transy}) reads
$[T^+_y(i{+}1,n{+}1)+T^-_y(i,n{+}1)] - [T^+_y(i,n)+T^-_y(i{+}1,n)] = 2\D\,\Pi_y$. With $T^\pm_y = E_y\pm B_z$ the
left side is $2\D(\mu_x\delta_tE_y + \delta_x\mu_tB_z)$, which is the first equation (\ref{eq:avgy}). The
difference gives $2\D(\mu_x\delta_tB_z + \delta_x\mu_tE_y) = 2\D\,\Omega_z$, the second equation
(\ref{eq:avgz}). The $z$ pair is treated in the same way. The map between the pairs and their sums and
differences is invertible, so the two forms are equivalent.
\end{proof}

\begin{theorem}[Gauss law and $\nabla\cdot\mathbf B$ for any shared closure]\label{thm:gauss}
For arbitrary fields $\bEx,\bBx$ at $(i+\frac12,n+\frac12)$ that are shared by both members of each transport
pair, the RIP step (\ref{eq:transy})--(\ref{eq:corrB}) satisfies (\ref{eq:gausscons}). Hence, if the current satisfies
the discrete continuity equation $\delta_t\rho + \delta_xj_x+\delta_yj_y+\delta_zj_z = 0$ at $(i+\frac12,j,k,n+\frac12)$,
the Gauss law is conserved exactly.
\end{theorem}
\begin{proof}
By Lemma~\ref{lem:avg},
\begin{align*}
\delta_tG &= \delta_x\delta_tE_x + \delta_y(\mu_x\delta_tE_y) + \delta_z(\mu_x\delta_tE_z)\\
&= \delta_x(\delta_y\mu_tB_z - \delta_z\mu_tB_y - j_x) + \delta_y(\delta_z\bBx - \delta_x\mu_tB_z - j_y)\\
&\quad + \delta_z(\delta_x\mu_tB_y - \delta_y\bBx - j_z)\\
&= -(\delta_xj_x + \delta_yj_y + \delta_zj_z),
\end{align*}
because the difference operators commute. $\bEx$ does not appear and $\bBx$ cancels. The divergence of
$\mathbf B$ is treated in the same way with the Faraday equations.
\end{proof}

\section{Charge-conserving depositions and the shared current source}
\label{app:deposit}
The continuity equation fixes only $\nabla\cdot\mathbf j$; the Villasenor--Buneman and the Esirkepov depositions choose
the divergence-free part differently. Villasenor--Buneman integrates the shape exactly along the straight path, split
at the cell boundaries. Esirkepov's current is that of a cloud whose one-dimensional form factors change linearly in
time, $S_a(t) = S_a(x_a^n) + (t-t^n)\,\Delta S_a/\Delta t$ ($a=x,y,z$): along the motion the transverse form factors are
interpolated linearly in time between the end points instead of being evaluated on the path (in 2D, the trapezoidal
rule for the line integral). For linear shapes the two coincide as long as the particle stays inside one cell, where
the form factor is linear. When the path crosses a cell boundary, i.e.\ a kink of the form factor, they differ by a
discrete curl: a pair of current loops around the crossed node, up to about 30\% of the maximal deposited current for
a crossing at mid-step (script \texttt{checks/esirkepov\_vb.py}). The conservation law (\ref{eq:gausscons}) holds for
either choice; the choice affects only the solenoidal (radiating) part of the deposited current.

In characteristic form the $y$ pair reads $\mathrm dT^\pm_y/\mathrm dt = \Pi_y\pm\Omega_z$ along $\mathrm dx/\mathrm dt=\pm c$.
This suggests giving each member the integral of $J_y$ along its own diagonal of the $(x,t)$ cell,
$I^\pm = \tau^{-1}\int_{t^n}^{t^{n+1}}J_y(x_{i+1/2}\pm c(t-t^{n+1/2}),t)\,\mathrm dt$, instead of the shared $j_y$.
The sum and the difference of the pair are Amp\`ere's and Faraday's laws (Lemma~\ref{lem:avg}). Integrated exactly
over the cell $[x_i,x_{i+1}]\times[t^n,t^{n+1}]$, Amp\`ere's law contains the cell average
$(h_x\tau)^{-1}\iint J_y\,\mathrm dx\,\mathrm dt$ and Faraday's law contains no current. Separate sources would add
the magnetic current $(I^+-I^-)/2$ to the second equation (\ref{eq:avgz}) and break the conservation of
$\nabla\cdot\mathbf B$; for a particle crossing the cell, $I^+-I^-$ is of the order of the current itself. A shared
source is therefore necessary, not only sufficient. The deposited $j_y$ at $(i+\frac12,n+\frac12)$ is the charge that
passes the face of the charge cell during the step, divided by the face area and $\tau$: it is a cell average in
$(x,t)$, the source of the integral form, and not a point value at the cell centre. For a smooth current the cell
average, the point value and the diagonal integrals differ by $O(h_x^2)$, so all three are second-order consistent.
A 2D test with a prescribed $J_z$ (script \texttt{checks/current\_split.py}, RIP-CC, $h_y=1.5h_x$) confirms this:
with shared sources $\nabla\cdot\mathbf B$ stays at round-off, whereas with diagonal integrals it reaches
$h_x|\nabla\cdot\mathbf B|/\max|\mathbf B|\approx10^{-3}$ for a smooth antenna current and $0.1$ for a thin current
sheet moving at $0.6c$. The error of $E_z$ converges at second order in all three cases.

\section{Discrete energy balance of the box closure}
\label{app:proof}
Denote by
\begin{equation}
M^\pm_y = \tfrac12\big[T^\pm_y\big]_{\rm start} + \tfrac12\big[T^\pm_y\big]_{\rm end}
\end{equation}
the average of a transport component over the two ends of its characteristic in the cell, e.g.\
$M^+_y(i+\frac12) = \frac12[T^+_y(i,n)+T^+_y(i{+}1,n{+}1)]$, and likewise $M^\pm_z$.

\begin{theorem}[Discrete Poynting theorem]\label{thm:energy}
With the box closure (\ref{eq:box}) the field energy satisfies (\ref{eq:poynting}), where $j_x\mu_tE_x$ is summed over
the $E_x$ points and $j_y\tilde E_y$, $j_z\tilde E_z$ over the $j_y$, $j_z$ points, with
\begin{equation}
\tilde E_y = \tfrac12\left(M^+_y + M^-_y\right) - \frac{\D^2}{4}\,\delta_y\delta_x\mu_tE_x,\qquad
\tilde E_z = \tfrac12\left(M^+_z + M^-_z\right) - \frac{\D^2}{4}\,\delta_z\delta_x\mu_tE_x .
\end{equation}
In vacuum the field energy is conserved exactly, and $\tilde E_y = \mu_x\mu_tE_y + O(\D^2)$.
\end{theorem}

\begin{proof}
We assume a periodic box (or fields that vanish at the boundaries), so that every sum by parts has no boundary
terms, and use the notation of Sec.~\ref{sec:structure}: nodes $i$ and cell centres $i+\frac12$ along $x$;
$\mu_x,\delta_x$ map nodes to cell centres and cell centres to nodes. Every equation below was checked
numerically with random fields, currents and closures in a periodic 3D box (script
\texttt{checks/poynting\_proof.py}, one assertion per equation; largest residual $3\times10^{-15}$ relative).

\paragraph{Step 1: energy along the characteristics}
For each transport component, e.g.\ $T^+_y$ in the cell $i+\frac12$, the transport equation (\ref{eq:transy})
gives, with $a = T^+_y(i{+}1,n{+}1)$ and $b = T^+_y(i,n)$, $a^2 - b^2 = (a+b)(a-b) = 2\D\,M^+_yS^+_y$, and the
same for $T^-_y$, $T^\pm_z$. In a periodic box every node at level $n+1$ (or $n$) is the end (or start) of exactly
one characteristic of each component. With $E_y^2 + B_z^2 = \frac12[(T^+_y)^2 + (T^-_y)^2]$ and
$E_z^2 + B_y^2 = \frac12[(T^+_z)^2 + (T^-_z)^2]$ the energy of the transverse fields changes by
\begin{equation}
\begin{split}
W_\perp^{n+1} - W_\perp^n &= \frac{\D}{2}\sum_{\rm cells}\left(M^+_yS^+_y + M^-_yS^-_y + M^+_zS^+_z + M^-_zS^-_z\right)\\
&= \D\sum_{\rm cells}\left(P_y\Pi_y + Q_z\Omega_z + P_z\Pi_z + Q_y\Omega_y\right),
\end{split}
\label{eq:a2}
\end{equation}
where we used (\ref{eq:sources}) and introduced the characteristic averages
\begin{equation}
\begin{gathered}
P_y = \tfrac12(M^+_y + M^-_y),\quad Q_z = \tfrac12(M^+_y - M^-_y),\\
P_z = \tfrac12(M^+_z + M^-_z),\quad Q_y = \tfrac12(M^+_z - M^-_z),
\end{gathered}
\end{equation}
the cell-centred counterparts of $E_y$, $B_z$, $E_z$, $B_y$.

\paragraph{Step 2: energy of the longitudinal fields}
From the correctors (\ref{eq:corrE}), (\ref{eq:corrB}),
$\frac12[(E_x^{n+1})^2 - (E_x^n)^2] = \mu_tE_x\,(E_x^{n+1}-E_x^n)$ and likewise for $B_x$:
\begin{equation}
\begin{split}
W_x^{n+1} - W_x^n &= \D\sum_{\rm nodes}\mu_tE_x\left(\delta_y\mu_tB_z - \delta_z\mu_tB_y - j_x\right)\\
&\quad - \D\sum\mu_tB_x\left(\delta_y\mu_tE_z - \delta_z\mu_tE_y\right).
\end{split}
\label{eq:a3}
\end{equation}

\paragraph{Step 3: node identities}
Consider node $i$ and the two cells $i\pm\frac12$ next to it. Of the eight end values of $T^\pm_y$ in
$\mu_x(M^+_y - M^-_y)|_i$, four sit at node $i$ and four at the nodes $i\pm1$; the transport equations of the two
cells replace the latter by values at node $i$ plus sources,
\begin{align*}
T^+_y(i{+}1,n{+}1) &= T^+_y(i,n) + \D S^+_y(i{+}\tfrac12), \\
T^+_y(i{-}1,n) &= T^+_y(i,n{+}1) - \D S^+_y(i{-}\tfrac12),\\
T^-_y(i{+}1,n) &= T^-_y(i,n{+}1) - \D S^-_y(i{+}\tfrac12), \\
T^-_y(i{-}1,n{+}1) &= T^-_y(i,n) + \D S^-_y(i{-}\tfrac12).
\end{align*}
With $T^+_y - T^-_y = 2B_z$, $T^+_y + T^-_y = 2E_y$,
$S^+_y + S^-_y = 2\Pi_y$ and $S^+_y - S^-_y = 2\Omega_z$, and in the same way for the $z$ pair (whose $T^-_z$ moves
to $+x$),
\begin{align}
\mu_tB_z &= \mu_xQ_z - \tfrac{\D^2}{4}\,\delta_x\Pi_y, & \mu_tE_y &= \mu_xP_y - \tfrac{\D^2}{4}\,\delta_x\Omega_z,\label{eq:a4y}\\
\mu_tB_y &= \mu_xQ_y + \tfrac{\D^2}{4}\,\delta_x\Pi_z, & \mu_tE_z &= \mu_xP_z + \tfrac{\D^2}{4}\,\delta_x\Omega_y\label{eq:a4z}
\end{align}
at every node. They follow from the transport equations alone and hold for
any closure. The same computation at the cell centre gives
$P_y = \mu_x\mu_tE_y + \frac{\D^2}{4}\delta_t\delta_xB_z$ and $P_z = \mu_x\mu_tE_z - \frac{\D^2}{4}\delta_t\delta_xB_y$.

\paragraph{Step 4: summation by parts}
For a node array $f$ and a cell array $g$ (with the transverse staggering of the respective components),
$\sum_{\rm nodes} f\,\delta_y\mu_xg = -\sum_{\rm cells} g\,\delta_y\mu_xf$, the same with $z$, and
$\sum_{\rm nodes} f\,\delta_x\delta_yg = \sum_{\rm cells} g\,\delta_y\delta_xf$. Moreover, for any closure,
\begin{equation}
\delta_y\Pi_y + \delta_z\Pi_z = -(\delta_yj_y + \delta_zj_z),\qquad \delta_y\Omega_y + \delta_z\Omega_z = 0,
\label{eq:a6}
\end{equation}
because the transverse differences commute: $\bBx$ and $\bEx$ drop out.

\paragraph{Step 5: cancellation}
Insert (\ref{eq:a4y}), (\ref{eq:a4z}) into (\ref{eq:a3}). The $E_x$ part becomes
$\D\sum\mu_tE_x(\delta_y\mu_xQ_z - \delta_z\mu_xQ_y) - \frac{\D^3}{4}\sum\mu_tE_x\,\delta_x(\delta_y\Pi_y + \delta_z\Pi_z)
- \D\sum\mu_tE_x\,j_x$. By Step 4 the first sum is $-\D\sum_{\rm cells}(Q_z\,\delta_y\mu_x\mu_tE_x - Q_y\,\delta_z\mu_x\mu_tE_x)$.
With the box closure, $\mu_x\mu_tE_x = \bEx$, so that, by $\Omega_z = \delta_y\bEx$ and $\Omega_y = -\delta_z\bEx$, it
equals $-\D\sum(Q_z\Omega_z + Q_y\Omega_y)$ and cancels the $Q$ terms of (\ref{eq:a2}) exactly. In the same way the
$B_x$ part becomes $\D\sum_{\rm cells}(P_z\,\delta_y\mu_x\mu_tB_x - P_y\,\delta_z\mu_x\mu_tB_x)
- \frac{\D^3}{4}\sum\mu_tB_x\,\delta_x(\delta_y\Omega_y + \delta_z\Omega_z)$; the last sum vanishes by (\ref{eq:a6}),
and with $\bBx = \mu_x\mu_tB_x$ the first cancels the $\bBx$ terms $P_y\,\delta_z\bBx - P_z\,\delta_y\bBx$ of
$P_y\Pi_y + P_z\Pi_z$ in (\ref{eq:a2}). What remains is
\begin{equation}
\begin{split}
W^{n+1} - W^n &= -\D\sum_{\rm cells}(P_yj_y + P_zj_z) - \D\sum_{\rm nodes}\mu_tE_x\,j_x\\
&\quad + \frac{\D^3}{4}\sum_{\rm nodes}\mu_tE_x\,\delta_x(\delta_yj_y + \delta_zj_z),
\end{split}
\end{equation}
where (\ref{eq:a6}) was used once more. A last summation by parts,
$\sum\mu_tE_x\,\delta_x\delta_yj_y = \sum j_y\,\delta_y\delta_x\mu_tE_x$, gives (\ref{eq:poynting}) with
$\tilde E_y = P_y - \frac{\D^2}{4}\delta_y\delta_x\mu_tE_x$ and $\tilde E_z = P_z - \frac{\D^2}{4}\delta_z\delta_x\mu_tE_x$.
In vacuum the right-hand side vanishes. The cell-centre relation of Step 3 gives
$\tilde E_y = \mu_x\mu_tE_y + O(\D^2)$.
\end{proof}

Only the cancellations of Step 5 use the closure; Steps 1--4 hold for any closure. For the characteristic closure
the $\bEx$ seen by $T^+$ and $T^-$ differ, the $Q$ terms of (\ref{eq:a2}) do not combine into
$Q_z\,\delta_y\mu_x\mu_tE_x$, and no quadratic invariant results (Fig.~\ref{fig:gain}).

\section{A dispersion-optimised closure}
\label{app:opt}
Because the conservation law (\ref{eq:gausscons}) leaves the closure free, the closure can be optimised for oblique
waves without losing charge conservation. Replacing $\bEx = \mu_x\mu_tE_x$ by $\mu_x\mu_t(1-\frac13\D^2\delta_x^2)E_x$
(and $\bBx$ likewise) removes the leading paraxial phase error: the errors are 3--10 times smaller up to $45^\circ$ for
$k\D\lesssim1$. The scheme stays neutrally stable, with a transient growth of at most 1.53 (tested for $\kappa\le100$)
instead of exact energy conservation.

\section{High-mode growth in the FBPIC runs of Sec.~\ref{sec:nm}}
\label{app:fbpic}
In the configuration of Sec.~\ref{sec:nm} the highest modes of FBPIC grow exponentially from round-off for $N_m\gtrsim5$ and, at $N_m = 10$, destroy
the wake within about 60\,fs as a grid-scale checkerboard in $\rho$ in $x$ and $r$ (Fig.~\ref{fig:b7}, bottom). The
growth does not depend on the number of particles in $\theta$, and it persists with the laser switched off (a cold
plasma at rest, loaded regularly in $\theta$, so that all modes start at round-off). In that case the growth rate
depends on the mode number itself, not on whether the mode is the highest one: the field energy e-folds at about
$0.16$--$0.28$, $0.6$, $0.75$--$1.0$ and $1.7$ per fs for $m = 7, 8, 9, 11$, and not at all for $m\le4$. With
electrons 1000 times heavier, $m = 9$ grows about seven times slower, so the plasma response takes part in the
growth; it is not an instability of the field solver alone. We have not investigated other FBPIC configurations
(finite-order stencils, Galilean coordinates, other shapes or filters).

\section{Implementation and performance in VLPL}
\label{app:impl}
\paragraph{Implementation} The same source of VLPL compiles for CPUs (OpenMP) and NVIDIA GPUs (CUDA) through a thin
portability layer of device kernels. MPI decomposes the domain along all three axes for VLPL-RIP and along $x$ for the
implicit and the quasi-cylindrical variants (one GPU per rank); the implicit solve uses the partition method of
Sec.~\ref{sec:solve}, which costs one collective per field and step with ten numbers per transverse eigenmode and
rank. Particles are pushed with the Higuera--Cary or the Boris pusher and use linear, quadratic or (in 3D) cubic
shapes. On the CPU the current is deposited by coloured tiles without atomic operations, so that results are
bit-identical for any number of threads. Moves longer than one cell, frequent with the implicit closure, are split
into straight segments. Boundaries are periodic, open along $x$ with exact particle currents at the edges and laser
injection, convolutional PML layers in $y,z$, a conducting wall or a radial absorbing layer in RZ, and a window moving
along $x$. With the box closure in 3D the transverse boundaries are periodic or PML layers; all 3D runs in this paper
are periodic in $y$ and $z$. Particles that enter a PML layer (or the radial absorbing layer in RZ) deposit their
current there, charge-conserving, and are removed once their shape no longer touches a physical node, so the Gauss
law holds in the physical domain and a plasma streaming through the layer drives no spurious transverse field. In the
moving window the plasma that enters is held for $3 + p$ cells for $p$ passes of the current filter, because the
closure of the filter at the front edge changes at every shift. A column of two species on different lattices is not
neutral at the grid scale (e.g.\ on a density ramp); its charge enters without a field, as the charge of a
non-neutral initial load does, and is kept as a fixed background. The Gauss law then stays at round-off while plasma
enters and leaves the window, also with a warm plasma and 32 modes. Output follows openPMD, and runs can be
checkpointed. One MPI rank and eight ranks agree to $10^{-11}$, and an RTX~5090 GPU reproduces the CPU diagnostics to
$2\times10^{-12}$.

\paragraph{Cost} Table~\ref{tab:timing} gives the measured time per step of the field solve and of the particles
(push, gather and deposition) with both closures, on one GPU (NVIDIA RTX~5090, otherwise idle) and on one CPU node
(two 12-core Intel Xeon E5-2697~v2, 24 OpenMP threads), for the laser-wakefield cases of Sec.~\ref{sec:results}. In RZ
the box closure makes the field solve 2--3 (CPU) and 6--9 (GPU) times more expensive than RIP-CC, but the particles
dominate the step: the field solve takes 2--10\% of the step on the CPU and, at $N_m = 10$, 7--8\% on the GPU. In 3D
Cartesian geometry the box closure costs much more: on the $256\times72\times72$ grid with one particle per cell and
species, its field solve is 7 (CPU) to 12 (GPU) times that of RIP-CC and about half of the whole step. The GPU is a
consumer card whose double-precision throughput is 1/64 of its single-precision one, so these GPU numbers say little
about data-centre GPUs. The current filter of Sec.~\ref{sec:filter} (two passes) adds a few milliseconds per step
(row ``filter''); the projection filter costs 4--8\,ms per step at $N_m = 2$ and up to 67\,ms (CPU) at $N_m = 10$. For
comparison, on the same GPU and at $N_m = 2$ (steps 50--1050 after the window starts) a step of the example of
Sec.~\ref{sec:nm} takes 5.0\,ms in VLPL-iRZ without the filter and 7.5--9.7\,ms in FBPIC. The 3D bubble run of
Sec.~\ref{sec:results} (15.4\,M cells, 138\,M macro-particles) takes 1085\,s with VLPL-RIP, and the corresponding FBPIC
run (3.1\,M macro-particles) 161\,s, both on the RTX~5090.

\begin{table}[t]
\centering
\caption{Wall time per step (ms) in VLPL: field solve, particles (push, gather, deposition; on the CPU in 3D also
the tile sort), and the whole step, for RIP-CC and the box iRIP. LWFA 3D: $256\times72\times72$ cells, one particle
per cell and species (Sec.~\ref{sec:results}); LWFA RZ: $256\times36$, two modes, $2\times2\times4$; FBPIC example:
$800\times50$, $2\times2\times4N_m$ particles per cell (Sec.~\ref{sec:nm}), averages over 2600 steps without the
current filter; ``filter'': the extra time per step of two passes of the filter of Sec.~\ref{sec:filter} (box iRIP).
GPU: RTX~5090; CPU: $2\times12$ cores Xeon E5-2697~v2.}
\label{tab:timing}
\small\setlength{\tabcolsep}{4pt}\begin{tabular}{llcccc}
\toprule
 & & \multicolumn{2}{c}{GPU} & \multicolumn{2}{c}{CPU}\\
case & & RIP-CC & box iRIP & RIP-CC & box iRIP\\
\midrule
LWFA 3D & fields & 0.37 & 4.5 & 21 & 142\\
 & particles & 3.2 & 3.2 & 121 & 122\\
 & step & 4.1 & 8.3 & 146 & 270\\
\midrule
LWFA RZ, $N_m = 2$ & fields & 0.16 & 0.98 & 1.0 & 2.0\\
 & particles & 1.3 & 1.3 & 34 & 32\\
 & step & 1.7 & 2.6 & 36 & 35\\
\midrule
FBPIC ex., $N_m = 2$ & fields & 0.30 & 2.6 & 2.3 & 6.2\\
 & particles & 1.9 & 1.9 & 47 & 47\\
 & filter & -- & 1.7 & -- & 4.7\\
 & step & 2.6 & 4.9 & 57 & 61\\
\midrule
FBPIC ex., $N_m = 10$ & fields & -- & 3.9 & -- & 26\\
 & particles & -- & 40 & -- & 1175\\
 & filter & -- & 3.7 & -- & 7\\
 & step & -- & 49 & -- & 1340\\
\bottomrule
\end{tabular}
\end{table}

\begingroup\raggedright

\endgroup
\end{document}